\documentclass[letterpaper,10pt]{extarticle}  
\usepackage{import}
\usepackage{local}
\usepackage[left=.65in,top=.65in,bottom=.65in,right=.65in]{geometry}
\title{Alloy Engineering of Chiral-Anomaly Transport Signatures into a Group-IV Semiconductor}

\author{
    \textbf{Michael D. Randle{\textsuperscript{1,$\dagger$,*}}}
    \textbf{Omar Concepci\'on{\textsuperscript{2,$\dagger$}}}
    \textbf{Patrick Zellekens{\textsuperscript{1,3,$\dagger$}}}
    \textbf{Marti Cabre Crawford{\textsuperscript{1}}}
    \textbf{Prateek Kaul{\textsuperscript{2}}}
    \textbf{Ambrishkumar J. Devaiya{\textsuperscript{2}}}
    \textbf{Jonas Buchhorn{\textsuperscript{2}}}
    \textbf{Koji Ishibashi{\textsuperscript{4}}}
    \textbf{Thomas Sch\"apers{\textsuperscript{2,5}}}
    \textbf{Detlev Gr\"utzmacher{\textsuperscript{2}}}
    \textbf{Norio Kumada{\textsuperscript{2}}}
    \textbf{Dan Buca{\textsuperscript{2,*}}} \\
    \vspace{1em}
    \begin{small}
        \textsuperscript{1}Basic Research Laboratories, NTT, Inc., 3-1 Morinosato-Wakamiya, Atsugi, Kanagawa 243-0198, Japan \\ 
        \textsuperscript{2}Peter Gruenberg Institute-9 and JARA-Fundamentals of Future Information Technologies, Forschungszentrum J\"ulich, J\"ulich, Germany \\
        \textsuperscript{3}Quantum Foundry Copenhagen, Ole Maaløesvej 7, Copenhagen, Denmark \\
        \textsuperscript{4}Center for Emergent Matter Science, RIKEN, 2-1 Hirosawa, Wako, Saitama 351-0198, Japan \\
        \textsuperscript{5}Department of Material Science, Tohoku University, Aobayama 2, Aobu-ku, Sendai 980-8579, Japan \\
        \textsuperscript{$\dagger$}Equal Contribution Authors \\
        \textsuperscript{*}Corresponding Authors: \textcolor{blue}{michael.randle@ntt.com, d.m.buca@fz-juelich.de} \\ 
    \end{small}
}

\date{}
\begin{document}
\maketitle
\thispagestyle{empty}


\vspace{1em}
\section{Abstract}

\noindent

    \textbf{Integration of chiral transport phenomena into the CMOS platform underlying modern computation has the potential to transform information processing. However, transport signatures associated with the chiral-anomaly have remained confined largely to low-symmetry, difficult to process materials and have been essentially unexplored in conventional CMOS-compatible semiconductors. Here we show that dilute carbon alloying drives the group-IV semiconductor germanium–tin (GeSn) into a distinct magnetotransport regime. Carbon-alloyed GeSn (CGeSn) films exhibit pronounced negative longitudinal magnetoresistance together with a robust planar Hall effect. The magnetic field, angular, temperature, and composition dependence of these responses follow the transport phenomenology of the chiral-anomaly and closely mirror that reported for established topological materials. Remarkably, these signatures emerge in a material whose global topological electronic structure is as of yet unexplored, revealing an unexpected transport regime beyond current theoretical descriptions of GeSn based alloys. The systematic evolution of this behavior with carbon incorporation demonstrates that material design approaches focused on dilute alloy engineering provide a powerful route to realizing chiral-anomaly transport signatures in conventional semiconductors. These results establish CGeSn as a CMOS-compatible platform for exploring emergent chiral transport phenomena and motivate the development of a microscopic theory capable of explaining their origin.}


\begin{doublespacing}

\vspace{1em}
\section{Introduction}

    Topology has emerged as a unifying principle in condensed matter physics, revealing that geometric properties of electronic wavefunctions in momentum space can govern macroscopic observables in solids. In topological semimetals, relativistic quasiparticles give rise to unconventional transport behavior associated with the chiral anomaly, a quantum mechanical effect originally formulated in high-energy physics \cite{Adler1969}. When electric and magnetic fields are applied in parallel, charge is pumped between nodes of opposite chirality, violating chiral charge conservation and producing distinctive transport signatures, most notably negative longitudinal magnetoresistance (NLMR) and the planar Hall effect (PHE) \cite{Nielsen1983,Son2013,Burkov2014,Burkov2015}. Although each of these effects can arise individually from non-topological mechanisms, their simultaneous observation alongside characteristic angular, magnetic field, temperature, and composition dependencies have emerged as a convincing experimental phenomenology indicative of chiral-anomaly transport in topological semimetals \cite{Burkov2017,Nandy2017,Ma2019}.

    \vspace{1em}

    Beyond fundamental significance, chiral-anomaly transport offers exciting opportunities for electronic devices through highly anisotropic, low-dissipation conduction channels with unusual robustness against scattering. Together with Berry curvature-driven transport, these properties provide promising routes toward ultra-low-power electronics and next generation spintronic architectures. To date, however, the complete transport phenomenology of the chiral-anomaly has been observed almost exclusively in low-symmetry, difficult to integrate materials having well established global topological electronic structures, including Cd\textsubscript{3}As\textsubscript{2}, Na\textsubscript{3}Bi, and the TaAs family. The existence of the chiral-anomaly is related to the anomalous velocity term present in the equations of motion for carriers in a representative band structure and is ultimately a consequence of Berry curvature \cite{Burkov2015,Ma2019}. Dirac and Weyl nodes in topological semimetals are sources or sinks of Berry curvature, satisfying this criterion, but the property is more general and thus transport signatures may be present in other novel condensed matter phases. Whether an equivalent transport regime can emerge or be engineered into a conventional semiconductor remains an open question. Demonstrating such behavior in the technologically mature group-IV semiconductor platform would therefore create a pathway toward CMOS-compatible quantum functionality. redThe results presented in this work broaden the current understanding of the microscopic conditions required for chiral-anomaly transport and what classes of materials may host these physics.

    \vspace{1em}

    Among group-IV semiconductors, germanium–tin (GeSn) has attracted considerable interest for photonic integration through its tunable direct bandgap, enabling group-IV lasers \cite{Wirths2015,Buca2022,Lukas2024}, as well as for quantum technologies through its strong spin–orbit coupling and long spin coherence times \cite{Kaul2025-1,Kaul2025-2,Shu2021}. GeSn is particularly intriguing because its electronic structure lies close to several theoretically predicted topological instabilities. In particular, increasing the Sn concentration is predicted to drive band inversion and stabilize a topological Dirac semimetal phase \cite{Lan2017,Kong2018,Ferrari2023}. However, the required Sn concentration ($\sim$28 at.\%) remains inaccessible in high-quality epitaxial layers because the large lattice mismatch between Ge and $\alpha$-Sn promotes thermodynamic instability and Sn segregation, thereby kinetically limiting growth well below this threshold \cite{Zheng2018,Driesch2017,Concepcion2025}.

    \vspace{1em}

    Recent theoretical work has revealed that the electronic structure of highly mismatched semiconductor alloys is governed not only by their average composition, but also by short-range order (SRO) \cite{Vogl2025}. In GeSn, specific local Sn–Ge atomic configurations have been identified and predicted to stabilize topological phases at experimentally accessible Sn concentrations ($\sim$10–15 at.\%), highlighting the remarkable sensitivity of the electronic structure to the local atomic environment \cite{Liang2025}. These studies suggest that topological electronic states in GeSn and related materials may be engineered through local atomic scale control rather than global composition alone \cite{Liang2025,Vogl2025}. Dilute carbon incorporation offers a distinct and technologically attractive means of modifying this local environment by simultaneously altering chemical bonding, strain, and electronic structure while partially compensating lattice strain introduced by Sn \cite{Concepcion2025,Gulyas2021,Stephenson2016,Broderick2019,Meng2024}. These characteristics make carbon-alloyed GeSn (CGeSn) an ideal platform for exploring whether strategies focused on local alloy engineering can induce transport related to the topological phases predicted for this material system while staying within the scope of integration friendly group-IV elements. To date, the transport properties of CGeSn have not been explored and very little is known about its electronic structure. It remains unknown whether carbon incorporation can drive the emergence of the chiral-anomaly transport phenomenology observed in established topological materials.

    \vspace{1em}

    In this work, dilute carbon concentrations ($<1$ at.\%) are incorporated during Sn-mediated epitaxial growth, where surface chemistry and local strain stabilize substitutional C within the ternary CGeSn lattice \cite{Concepcion2025}. Comprehensive magnetotransport measurements reveal that CGeSn accesses a distinct transport regime consistent with that established for the chiral-anomaly. A robust set of transport signatures emerges, including NLMR and PHE, each exhibiting systematic magnetic field, angular, temperature, and composition dependencies. Individual transport signatures such as NLMR can arise from multiple microscopic mechanisms and analysis therefore focuses on the combined evolution of several complementary aspects of magnetotransport rather than any single experimental observable. The visibility of these effects at low-temperature is enhanced by the weak background orbital magnetoresistance of the dilute alloys, minimizing masking contributions commonly encountered in established topological materials. Core behaviors of the transport phenomenology are entirely absent in the reference GeSn alloy and rather evolve systematically as a consequence of increasing carbon incorporation.

\vspace{1em}
\section{Results}\label{Results}

\subsection{Carbon incorporation in CGeSn alloys}\label{C_Incorp}

\begin{figure}[htbp]
	    \centering
	    \includegraphics[width=1\textwidth]{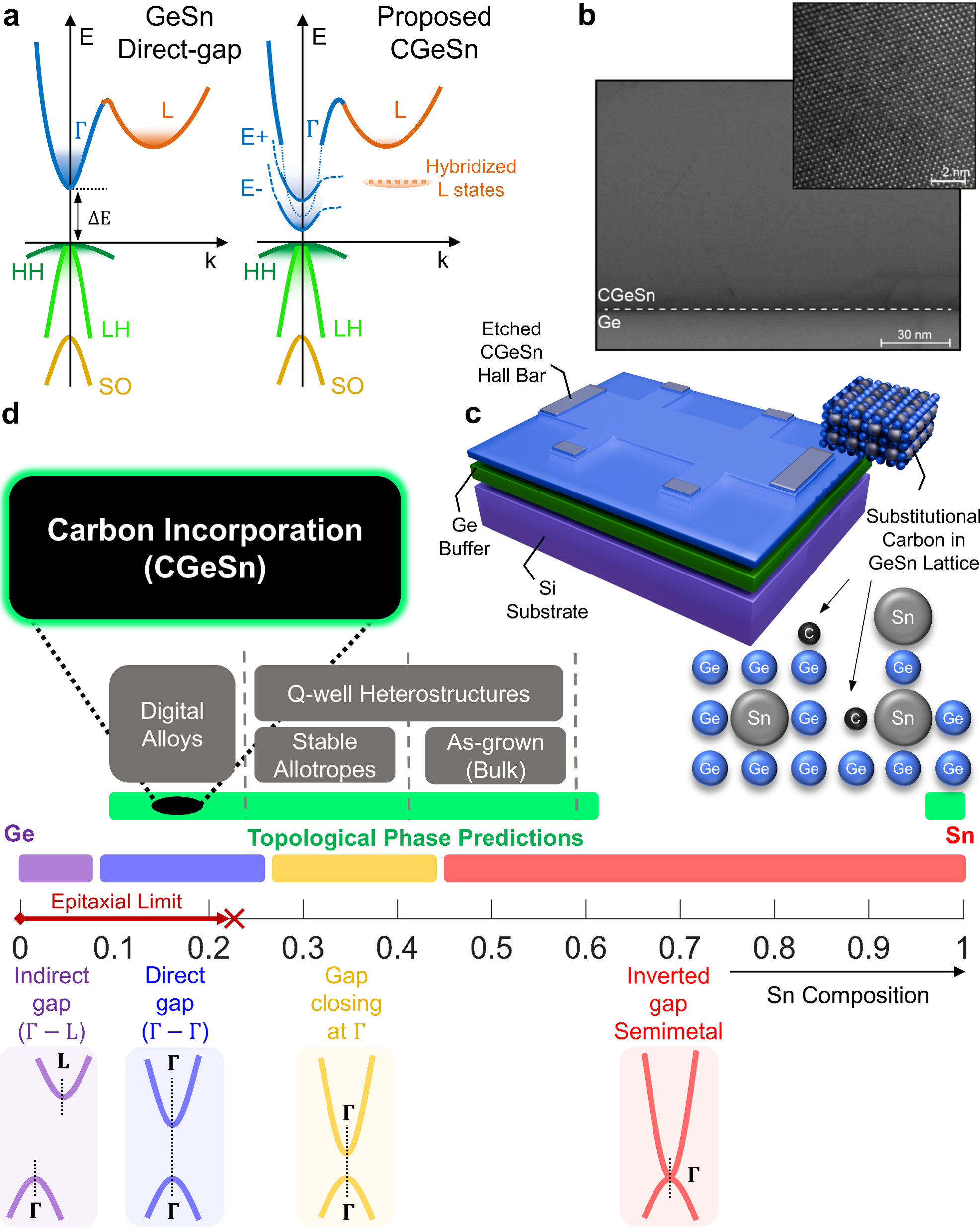}
        \caption{\textbf{Band structure evolution and material considerations:} (a) Schematic illustration of the proposed evolution of the low-energy electronic structure with carbon incorporation based on the established band structure of the parent alloys GeSn and GeC. The dotted blue line in the right-ordinate indicates the nominally unperturbed conduction band edge that is split into $E_+$ and $E_-$ by the band-anticrossing interaction. (b) High-resolution TEM image of the C12 alloy, demonstrating its high-crystalline quality. (c) Schematic of substitutional carbon incorporation into the parent GeSn crystal lattice. (d) Outline of the various regimes enabled by alloying of Ge and Sn, color coded by gap alignment and arranged by consideration of literature reports. Several predicted platforms for topological phases are indicated, with the present work on carbon incorporation highlighted.}
	    \label{fig1}
    \end{figure}

    Alloying Sn with Ge progressively lowers the conduction band $\Gamma$ valley relative to the indirect L valley, driving an indirect-to-direct bandgap transition in bulk GeSn \cite{Polak2017,ODonnell2021} (\textcolor{blue}{Fig.~\ref{fig1}(a), left-ordinate}). At elevated Sn concentrations, the electronic structure is predicted to approach a band inverted regime capable of supporting nontrivial topological phases \cite{Lan2017,Kong2018,Ferrari2023}. Finally, in the majority Sn limit, the alloy tends to an inverted gap semimetal phase. These key alloying regimes are illustrated in \textcolor{blue}{Fig.~\ref{fig1}(d)}, with this work's platform highlighted. Carbon incorporation introduces an additional perturbation to this evolving electronic structure. Substitutional C (\textcolor{blue}{Fig.~\ref{fig1}(c)}) couples strongly to $\Gamma$-derived conduction states, producing a band-anticrossing interaction that splits the lowest conduction band into two primary subbands ($E_+$ and $E_-$) shifted to lower energies (\textcolor{blue}{Fig.~\ref{fig1}(a), right-ordinate}), analogous to predictions for GeC alloys \cite{Gulyas2021,Meng2024}. While explicit calculations for dilute semiconductor alloys, especially in the presence of SRO effects, is currently challenging \cite{Stephenson2016,Broderick2019,Gulyas2021,Fuchs2024}, SRO effects are expected to be substantial when alloying with strongly perturbative elements such as carbon. In particular, the nature of the band-anticrossing interaction under the influence of carbon in more complex ternary compounds such as CGeSn depends strongly on local properties and perturbed atomic arrangements \cite{Kirwan2019,Meng2024}, further emphasizing the importance of SRO. The combined interplay of Sn-driven band convergence, carbon-induced $\Gamma$-state renormalization, SRO, which remains unexplored in ternary CGeSn alloys, is therefore expected to reshape the low-energy electronic structure, creating conditions favorable for observing topological transport while staying within practical epitaxial growth limits. Whether these electronic modifications give rise to the transport phenomenology associated with the chiral-anomaly has yet to be established.

    \vspace{1em}

    In this study, CGeSn alloys containing 0.06, 0.12, and 0.18 at.\% carbon (denoted C6, C12, and C18) are investigated together with a carbon-free GeSn reference (C0). X-ray diffraction and Rutherford backscattering spectroscopy show that higher carbon incorporation promotes higher effective Sn concentrations, increasing from 14 at.\% in C0 to 17 at.\% in C18. (\textcolor{blue}{Methods Tab.~\ref{tab:1}}). This range of Sn concentration corresponds to the direct-gap regime highlighted in \textcolor{blue}{Fig.~\ref{fig1}(d)} and is far below the concentration required by theory to access a topological phase. The increase in Sn concentration is therefore expected to modestly decrease the $\Gamma$ point bandgap, but is unlikely by itself to account for the pronounced qualitative evolution of the magnetotransport that is observed upon dilute C incorporation. Importantly, the only growth process free parameter is the C precursor gas (CBr\textsubscript{4}) flow rate while other partial pressures are held constant, implying that the promoted Sn incorporation is related to carbon's effect on the lattice and not growth conditions.

    \vspace{1em}
    
    The resulting strain from the Sn enhancement progressively drives the alloy into a metastable regime, while carbon suppresses strain relaxation and defect formation \cite{Concepcion2025}. The highest carbon concentration investigated (C18) marks the present epitaxial growth limit, beyond which extended crystalline defects begin to form. Below this limit, the band structures of both CGeSn and GeSn are modified slightly by the presence of strain \cite{Concepcion2025}. This point has been studied extensively in the context of GeSn lasers where it was observed that strain adjusts the separation energy of the $\Gamma$ and L valleys in the conduction band while perturbing the degeneracy of the heavy and light hole bands in the valance band \cite{Buca2022}. It has been shown that a topological phase can be stabilized even with in-plane biaxial compressive strains of up to $\approx 3\%$, a value significantly higher than present in these CGeSn layers \cite{Lan2017}. The secondary effects of C incorporation such as Sn incorporation, strain, and changes in local atomic ordering, preclude an exact understanding of the microscopic effects of C on the lattice, but nonetheless it is a key tuning parameter in enabling this transport regime.

    \vspace{1em}

    The electrically active carrier concentration, resolved layer-by-layer by electrochemical capacitance-voltage (ECV) profiling (\textcolor{blue}{Fig.~S1(c)}) and confirmed by Hall effect measurements (\textcolor{blue}{Fig.~S1(a,b)}), increases systematically with carbon incorporation, while all samples retain the p-type character typical of GeSn alloys (\textcolor{blue}{Supplementary Materials SI-1}). Consequently, the reference alloy (C0) exhibits the strong, thermally activated transport expected for a conventional semiconductor while carbon incorporation progressively suppresses this insulating behavior, resulting in a weak, almost temperature independent resistance (\textcolor{blue}{Fig.~S1(d)}). This basic characterization is consistent with progressive narrowing of the bandgap and a shift of the Fermi level toward the valence band edge. The position of the Fermi level influences the strength of chiral-anomaly and is an important point for future work in relating transport in CGeSn to the presence of a topological phase. A meaningful Fermi level shift relative to the valance band edge may also affect other properties of magnetotransport, however, this influence is expected to be weak in the present devices (\textcolor{blue}{Supplementary Materials SI-4}).

    \vspace{1em}
    
    The principal conclusions of this work are established from the most dilute CGeSn alloys (C6 and C12), which exhibit high-crystalline quality, exemplified by the C12 sample through high-resolution transmission electron microscopy (HR-TEM) (\textcolor{blue}{Fig.~\ref{fig1}(b)}). The C18 sample is retained, however, to illustrate the evolution of the transport response as carbon incorporation approaches the current growth limit. Additional details of the material growth, structural characterization, device fabrication, and transport measurements are described in the \textcolor{blue}{Methods}.

\subsection{Negative Longitudinal Magnetoresistance in CGeSn}\label{NLMR}

\begin{figure}[htbp]
        \centering
	    \includegraphics[width=1\textwidth]{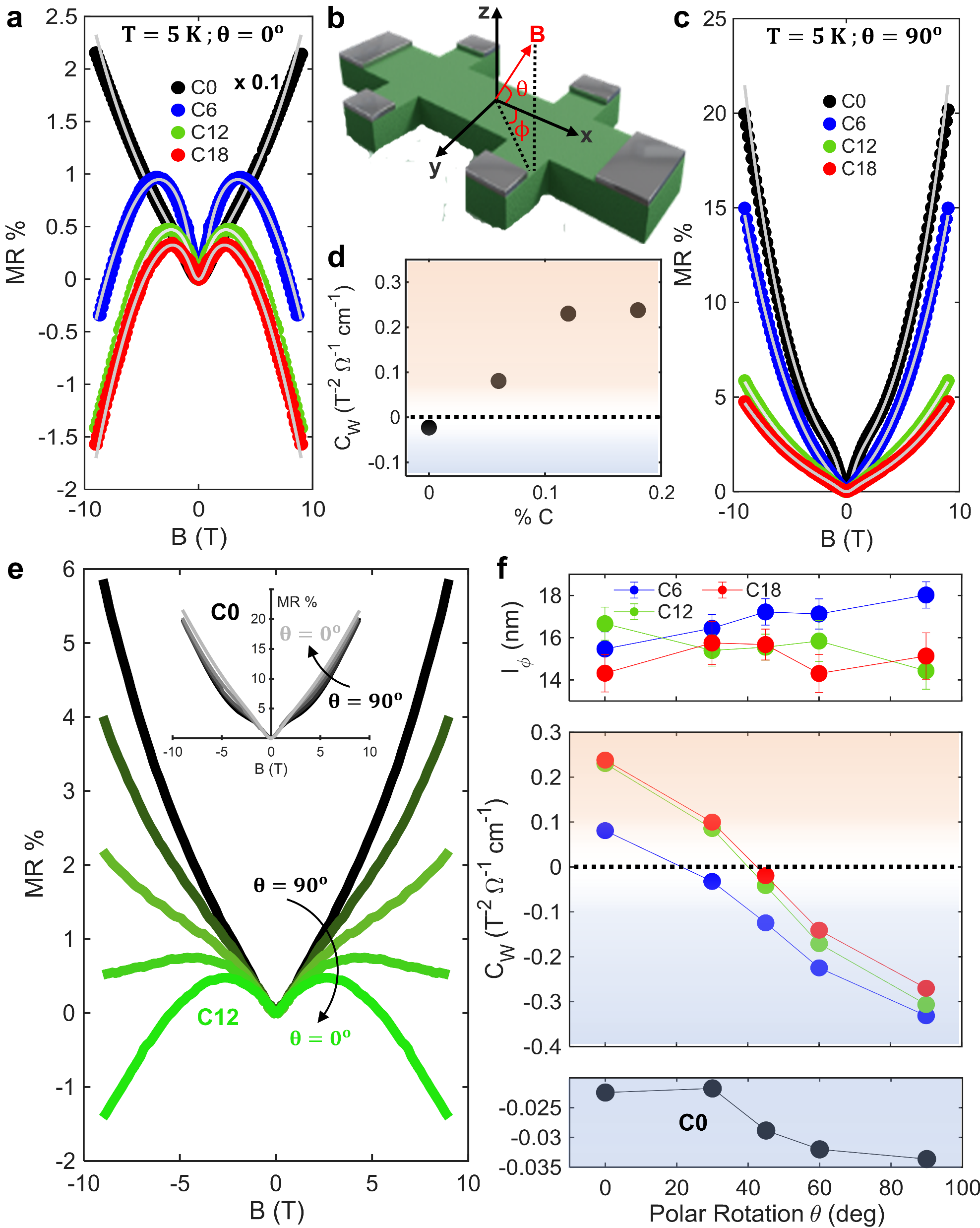}
	    \caption{\textbf{Negative longitudinal magnetoresistance and its angular evolution in CGeSn:} (a) Normalized magnetoresistance as a function of magnetic field for the in-plane configuration ($\theta=0^\circ$). (b) Schematic illustrating the polar ($\theta$) and planar ($\phi$) angle conventions used in the magnetotransport measurements. (c) Normalized magnetoresistance as a function of magnetic field for the out-of-plane configuration ($\theta=90^\circ$). (d) Conductivity enhancement coefficient, $C_W$, extracted from the Lu-Shen analysis for the CGeSn alloys. (e) Angular dependence of the normalized magnetoresistance for the C12 alloy (main panel) and the reference GeSn alloy C0 (inset). (f) Phase coherence length, $l_\phi$ (top), and conductivity enhancement coefficient, $C_W$ (middle and bottom), extracted from the Lu-Shen analysis as a function of $\theta$. The gray lines in (a,c) correspond to fits to the Lu-Shen model. The blue/orange gradient in panels (d,f) corresponds to regions consistent with orbital and chiral-anomaly transport, respectively.}
	    \label{fig:Fig2}
    \end{figure}

    Magnetotransport measurements (\textcolor{blue}{Methods}) were performed as a function of temperature and magnetic field orientation relative to the sample surface ($\theta$) and current direction ($\phi$) (\textcolor{blue}{Fig.~\ref{fig:Fig2}(b)}). Core aspects of which were reproduced across multiple Hall bar devices (\textcolor{blue}{Fig.~S5(a,b)}) fabricated from isolated regions of the source wafers and independently verified in three laboratories (\textcolor{blue}{Supplementary Materials SI-5}). The defining experimental observation is emergence of a pronounced negative longitudinal magnetoresistance (NLMR) in CGeSn devices, a transport signature commonly associated with chiral-anomaly transport, and absent in the reference GeSn sample. \textcolor{blue}{Figure~\ref{fig:Fig2}} presents the normalized magnetoresistance, $(\rho_{xx}(B)-\rho_{xx}(0))/\rho_{xx}(0)$, measured at low-temperature for magnetic fields applied either parallel ($\theta=0^\circ$) or perpendicular ($\theta=90^\circ$) to the sample surface. For out-of-plane magnetic fields (\textcolor{blue}{Fig.~\ref{fig:Fig2}(c)}), all samples exhibit positive magnetoresistance with an approximately quadratic field dependence, consistent with conventional orbital magnetoresistance arising from Lorentz force-driven carrier dynamics.

    \vspace{1em}
    
    A fundamentally different response emerges when the magnetic field is aligned parallel to both the sample surface and current direction (\textcolor{blue}{Fig.~\ref{fig:Fig2}(a)}). Under this configuration, all CGeSn devices exhibit pronounced NLMR, whereas the reference sample (C0) maintains a conventional positive magnetoresistance over the entire field range, in agreement with previous magnetotransport studies of GeSn \cite{Kaul2025-2,Bradicich2024,Marchionni2021}. The details of this field evolution are equally distinctive. At low magnetic fields, the CGeSn alloys exhibit a positive magnetoresistance that crosses over into a pronounced negative contribution at higher fields. This evolution closely resembles behavior reported in established topological semimetal systems, where weak antilocalization (WAL) dominates at low-fields due to the nontrivial $\pi$ Berry phase acquired by carriers traversing closed orbits on the Fermi surface and the competition of this interaction with disorder \cite{Li2015,Li2016,Wang2016,Zhang2020,Liang2014,Ramshaw2018}. Then in the semiclassical regime and at moderate fields, a chiral-anomaly-induced conductivity enhancement emerges. Motivated by this close correspondence, the magnetoconductance is analyzed within the Lu-Shen framework developed for topological semimetals:

    \vspace{1em}

    \begin{equation}
        \begin{aligned}
                \sigma_{\theta=0^\circ(90^\circ)}(B) = -C_{WAL}\left(\sqrt{B}\left(\frac{B^2}{B^2+B_c^2}\right)+\gamma B^2\left(\frac{B_c^2}{B^2+B_c^2}\right)\right) + \sigma_0 + C_W\sigma_{ca(orb)}(B)
        \end{aligned}
    \label{eq:1}
    \end{equation}

    \vspace{1em}

    The coefficient $C_{\rm WAL}$ quantifies the WAL strength, while $B_c\propto 1/l_\phi^2$ defines the crossover between $\sqrt{B}$ and $B^2$ regimes determined by competition of the phase coherence length ($l_\phi$) and the magnetic length ($l_B$) scales. This crossover becomes evident at higher temperatures when $l_\phi$ is reduced by thermally enhanced scattering mechanisms. The second term is the zero field conductivity ($\sigma_0$) and the final term describes either the conductivity enhancement associated with chiral-anomaly transport ($\sigma_{ca}$) or the conductivity suppression arising from conventional orbital magnetoresistance ($\sigma_{orb}$). To first order they exhibit the same quadratic field proportionality up to a sign difference, captured by the conductivity enhancement coefficient, $C_W$. The model therefore separates the isotropic quantum interference contribution from the orientation dependent transport channel responsible for the observed NLMR. To assess the robustness of the extracted transport parameters, all datasets were additionally analyzed using the full three dimensional localization model of Nakamura et al. \cite{Nakmura2020}. The Lu-Shen formalism corresponds to the strong spin orbit coupling limit of this more general description, and both approaches yield consistent values for the extracted transport parameters. A more detailed explanation of the two models is provided in the \textcolor{blue}{Methods} and \textcolor{blue}{Supplementary Materials SI-2} alongside comparison plots of the important fitting parameters (\textcolor{blue}{Fig.~S3(a,b)}).

    \vspace{1em}

    The magnetoconductivity of all CGeSn devices is well described by \textcolor{blue}{Eq.~(\ref{eq:1})} over the entire magnetic field range for both field orientations, evidenced by the gray fitting lines superimposed on the raw data in \textcolor{blue}{Fig.~\ref{fig:Fig2}(a,c)}. Remarkably, for magnetic fields applied parallel to the current, the extracted value of $C_W$, increases monotonically with carbon incorporation (\textcolor{blue}{Fig.~\ref{fig:Fig2}(d)}), providing a quantitative link between NLMR and alloy composition. Importantly, the magnitude of $C_W$ is comparable to that reported for established topological semimetals \cite{Huang2015,Zhang2020,Wang2016,Lv2017}, with the additional benefit of composition tunability in CGeSn alloys.

    \vspace{1em}

    Chiral-anomaly transport depends sensitively on the relative orientation between the current and magnetic field. Accordingly, the magnetic field was rotated away from the sample plane, defined by the polar angle $\theta$. As the field is tilted from the in-plane configuration ($\theta=0^\circ$), all CGeSn devices exhibit a continuous crossover from NLMR to conventional positive magnetoresistance (C12 shown in \textcolor{blue}{Fig.~\ref{fig:Fig2}(e)}). In contrast, the reference GeSn alloy (C0) exhibits positive magnetoresistance throughout the entire angular range (\textcolor{blue}{inset to Fig.~\ref{fig:Fig2}(e)}).

    \vspace{1em}
    
    To quantify this evolution, the angular dependence was analyzed using the same transport framework introduced above. The result of which is summarized in \textcolor{blue}{Fig.~\ref{fig:Fig2}(f)}. Two key conclusions emerge from this analysis. First, $l_\phi\approx15$ nm remains nearly constant over the entire angular range (\textcolor{blue}{Fig.~\ref{fig:Fig2}(f), top panel}), consistent with isotropic WAL \cite{Lu2014,Nakmura2020,Bergmann1984}. Second, and most importantly, the angular dependence of $C_W$ (\textcolor{blue}{Fig.~\ref{fig:Fig2}(f), middle panel}) captures a crossover between a conductivity enhanced transport regime (in-plane) and a conventional orbital magnetotransport regime observed as the field is rotated out-of-plane. As $\theta$ increases, $C_W$ decreases and changes sign, indicating suppression of the conductivity enhanced transport channel responsible for the observed NLMR. The angle at which this sign change occurs increases monotonically with carbon concentration, emphasizing the role of carbon in enabling and strengthening the conductivity enhanced transport. This is in direct contrast with C0, where the sign of $C_W$ remains negative and varies weakly for all conditions (\textcolor{blue}{Fig.~\ref{fig:Fig2}(f), bottom panel}). The angular persistence of the NLMR observed in the CGeSn samples is comparable to that reported in Na\textsubscript{3}Bi and Cd\textsubscript{3}As\textsubscript{2} \cite{Xiong2015,Li2015}, but strong suppression is also possible in nearly compensated systems \cite{Ali2014} and has been observed in WTe\textsubscript{2} \cite{Wang2016}.

    \vspace{1em}
    
    Taken together, the magnetic field and angular dependence establish a robust conductivity enhanced transport regime that evolves systematically with carbon incorporation while preserving an isotropic WAL background, behaviors characteristic of the chiral-anomaly, across an increasingly broad parameter space. The close correspondence with the established transport phenomenology of the chiral-anomaly motivates the complementary planar Hall measurements presented below, which provide a more stringent test of the origin of the observed transport.
    
\subsection{Planar Hall effect and Anisotropic Magnetotransport}\label{PHE}

    The magnetic field and angular dependence presented above establish a robust conductivity enhanced transport regime in CGeSn. However, these observations alone do not uniquely identify its origin because NLMR can also arise from several non-topological mechanisms \cite{Andreev2017} (\textcolor{blue}{Supplementary Material SI-4}). A more stringent test is provided by the combined evolution of the planar Hall effect (PHE) and anisotropic magnetoresistance (AMR), whose characteristic angular and magnetic field dependence cannot be explained by current inhomogeneity \cite{Yoshida1980,Liang2018,Naumann2020} or conventional orbital magnetotransport alone \cite{Burkov2017,Nandy2017,Ma2019}. For an isotropic system in the semiclassical limit, the in-plane angular dependence of the longitudinal resistivity ($\rho_{xx}$) and transverse resistivity ($\rho_{xy}$) is given by

    \vspace{1em}
    
    \begin{equation}
        \begin{aligned}
            \rho_{xx}(\phi) = \rho_{\phi=90^\circ} - \Delta \rho_{xx} \cos^2{\phi} & \quad; & \rho_{xy}(\phi) = - \Delta \rho_{xy} \sin{\phi}\cos{\phi}
        \end{aligned}
        \label{eq:2}
    \end{equation}

\begin{figure}[htbp]
	    \centering
	    \includegraphics[width=1\textwidth]{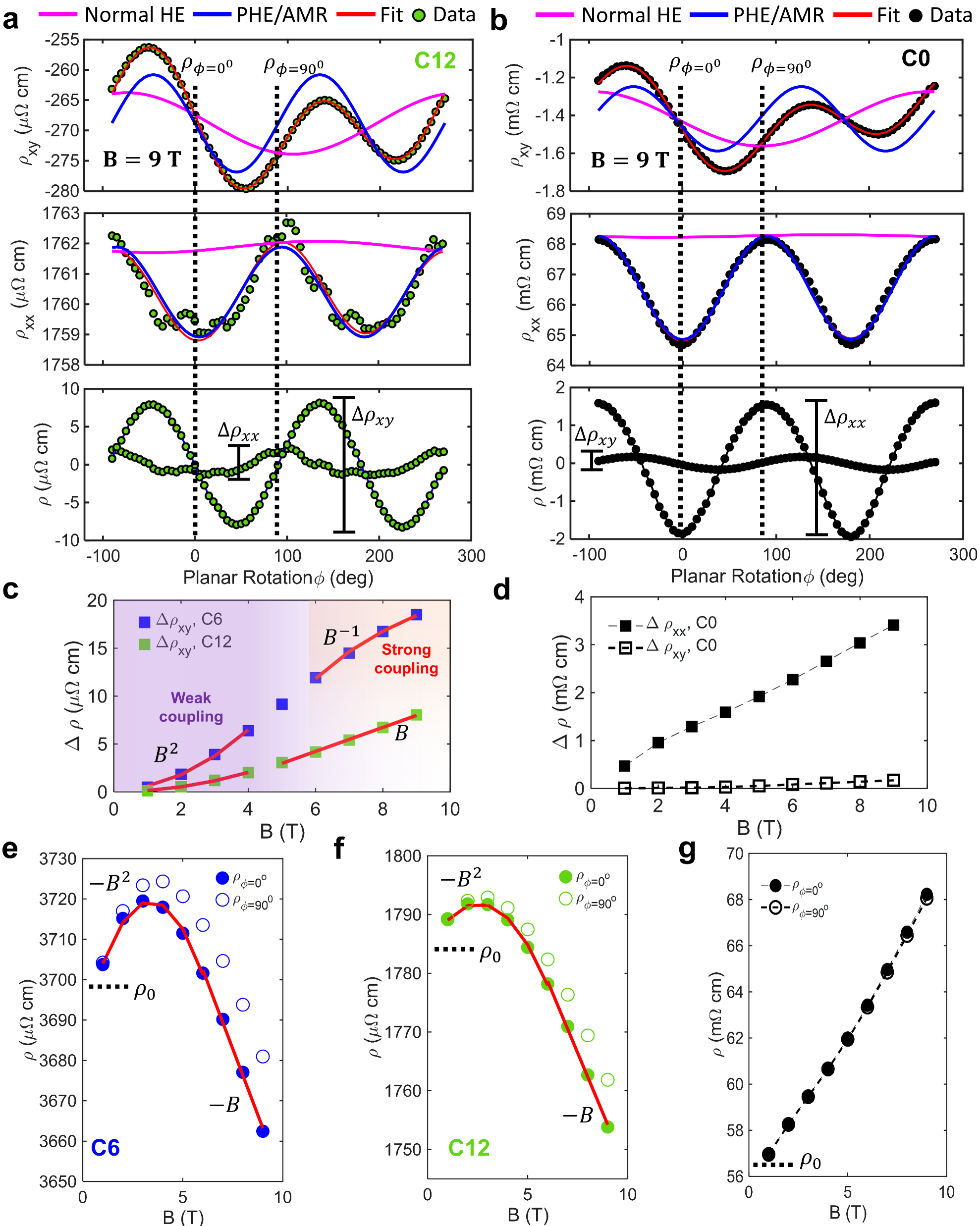}
	    \caption{\textbf{Planar Hall effect and Anisotropic Magnetotransport in CGeSn:} (a,b) Angular dependence of the longitudinal ($\rho_{xx}$) and transverse ($\rho_{xy}$) resistivities for the C12 and reference GeSn (C0) alloys. Symbols represent the experimental data and solid red lines the fits to Eq.~(\ref{eq:2}). The fitted contributions from the conventional Hall effect (magenta) and the AMR/PHE components (blue) are also shown. Bottom panels display the extracted AMR and PHE signals. (c) Magnetic field dependence of the PHE amplitude for the C6 and C12 alloys. The low-field, intermediate-, and high-field regimes are indicated, with the corresponding limiting behaviors shown as solid red lines. (d) Magnetic field dependence of the AMR and PHE amplitudes for the reference alloy (C0). (e-g) Parallel ($\rho_{\phi=0}$) and orthogonal ($\rho_{\phi=90}$) transport channels extracted from the AMR/PHE analysis for the C6, C12, and C0 alloys, respectively. Solid red lines represent the corresponding fits described in the main text.}
	    \label{fig:Fig3}
    \end{figure}

    \vspace{1em}

    where the amplitudes $\Delta\rho_{xx}$ and $\Delta\rho_{xy}$ are assumed to be equal and given by $\Delta\rho=\rho_{\phi=90^\circ}-\rho_{\phi=0^\circ}$. Here, $\rho_{\phi=90^\circ}$ and $\rho_{\phi=0^\circ}$ denote the resistivities measured with an in-plane magnetic field ($\theta=0^\circ$) oriented perpendicular and parallel to the current direction, respectively. The extracted angular components, together with the reference values of $\rho_{\phi=90^\circ}$ and $\rho_{\phi=0^\circ}$, are shown alongside the experimental data and the complete fitting curves in \textcolor{blue}{Fig.~\ref{fig:Fig3}(a,b)}. Details of the fitting procedure, correction for the conventional Hall contribution, and extraction of the AMR and PHE amplitudes are provided in the \textcolor{blue}{Methods}.

    \vspace{1em}

    Although the PHE and AMR are expected to exhibit comparable amplitudes in the semiclassical limit, this balance is rarely observed experimentally because AMR often contains spurious contributions from conventional orbital magnetoresistance \cite{Liang2018}. This imbalance is clearly reflected in the low-temperature response of the reference sample and serves as a means of distinction with the carbon-alloyed samples. For the reference alloy C0 (\textcolor{blue}{Fig.~\ref{fig:Fig3}(b), bottom panel}), the transport is overwhelmingly AMR-dominated, with $\Delta\rho_{xx}$ exceeding $\Delta\rho_{xy}$ by more than a factor of twenty at 9 T (\textcolor{blue}{Fig.~\ref{fig:Fig3}(d)}). In contrast, all CGeSn alloys exhibit a PHE-dominated response, with $\Delta\rho_{xy}$ exceeding $\Delta\rho_{xx}$ by factors of 1.2-2.7, depending on carbon concentration (\textcolor{blue}{Fig.~\ref{fig:Fig3}(a), bottom panel}). This systematic transition from AMR-dominated to PHE-dominated transport demonstrates that carbon incorporation strongly suppresses the conventional orbital magnetoresistance while promoting the unconventional anisotropic transport related to the observed NLMR.

    \vspace{1em}

    The magnetic field dependence of the PHE exhibits the characteristic evolution expected for chiral-anomaly transport (\textcolor{blue}{Fig.~\ref{fig:Fig3}(c)}). The response evolves from a quadratic low-field dependence (weak coupling), through an intermediate approximately linear regime, toward high-field saturation (strong coupling), with the solid red lines denoting fits to the corresponding limiting forms. Within the semiclassical description, this evolution reflects the competition between the anomaly coupling length ($l_a\propto1/B$) and the chiral charge diffusion length ($l_c$) in sufficiently large samples \cite{Burkov2017}, and has been identified as a characteristic signature of chiral-anomaly transport in established topological materials \cite{Li2018,Wu2018,Zhang2020,Nandy2017,Ma2019,Ishizuka2019,Suh2024}. Although the available magnetic field range is insufficient to reach complete saturation in C12, the C6 alloy clearly approaches this regime.

    \vspace{1em}

    The differing saturation behavior of C6 and C12 is consistent with the relation $l_c\propto\sqrt{\tau_c}$, where $\tau_c$ denotes the chiral charge relaxation time. The earlier onset of saturation in C6 therefore suggests a longer chiral diffusion length, consistent with its lower alloy disorder. Equally noteworthy, the magnitude of the PHE observed in CGeSn is comparable to that reported for established topological semimetals, while exceeding by several orders of magnitude the values expected from spin dependent scattering in ferromagnetic systems \cite{Kokado2012}. Together, these observations strongly support a common transport phenomenology while effectively ruling out conventional magnetic mechanisms as the origin of the observed response. The dominance of the PHE together with its characteristic magnetic field evolution is consistent with chiral-anomaly transport. 

    \vspace{1em}
    
    A final, even more stringent test is obtained by resolving the transport into the parallel ($\rho_{\phi=0}$) and orthogonal ($\rho_{\phi=90}$) channels, since the conductivity enhancement associated with the chiral-anomaly is expected to appear predominantly in the parallel channel \cite{Burkov2017}. These components are extracted directly from the PHE and AMR using \textcolor{blue}{Eq.~(\ref{eq:2})} and are shown as a function of magnetic field in \textcolor{blue}{Fig.~\ref{fig:Fig3}(e-g)}, together with the zero field resistivity ($\rho_0$) for reference. The field dependence of the parallel channel closely follows that of the PHE, consistent with the relation $\Delta\rho_{xy}=\rho_{\phi=90}-\rho_{\phi=0}$. Both C6 and C12 exhibit a clear crossover from a quadratic ($-B^2$) to an approximately linear ($-B$) field dependence (\textcolor{blue}{Fig.~\ref{fig:Fig3}(e,f)}). Once the WAL contribution is overcome, $\rho_{\phi=0}$ decreases below $\rho_0$, directly demonstrating that transport in the semiclassical regime is governed by an enhancement of conductivity in the parallel channel, a stringent transport signature expected of the chiral-anomaly.

    \vspace{1em}
        
    For an ideal planar measurement, the orthogonal channel is expected to remain equal to $\rho_0$ at finite magnetic fields because the Lorentz force within the plane vanishes. In practice, however, small positive magnetoresistance contributions commonly arise from residual orbital effects, including in-plane anisotropy and slight out-of-plane field misalignments \cite{Liu2019,Meng2020,Li2020,Sonika2023,Li2019,Liang2019}. When these conventional contributions are sufficiently suppressed, theory predicts that the orthogonal channel may also exhibit a weak conductivity enhancement arising from Berry curvature-induced modifications of the electronic phase space \cite{Ma2019}. The exceptionally weak orbital magnetoresistance of CGeSn provides direct access to this regime. Accordingly, $\rho_{\phi=90}$ is also observed to decrease with increasing magnetic field, although considerably more weakly than the parallel channel (\textcolor{blue}{Fig.~\ref{fig:Fig3}(e,f)}). The simultaneous enhancement of both transport channels, dominated by the parallel conductivity as expected for chiral-anomaly transport, has not, to our knowledge, been reported previously in studies of candidate or well established topological materials. In contrast, the reference alloy (C0) exhibits only a negligible separation between the two channels, both of which increase monotonically with magnetic field (\textcolor{blue}{Fig.~\ref{fig:Fig3}(g)}), fully consistent with conventional magnetoresistance \cite{Liu2019}.

    \begin{figure}[htbp]
    	\centering
    	\includegraphics[width=1\textwidth]{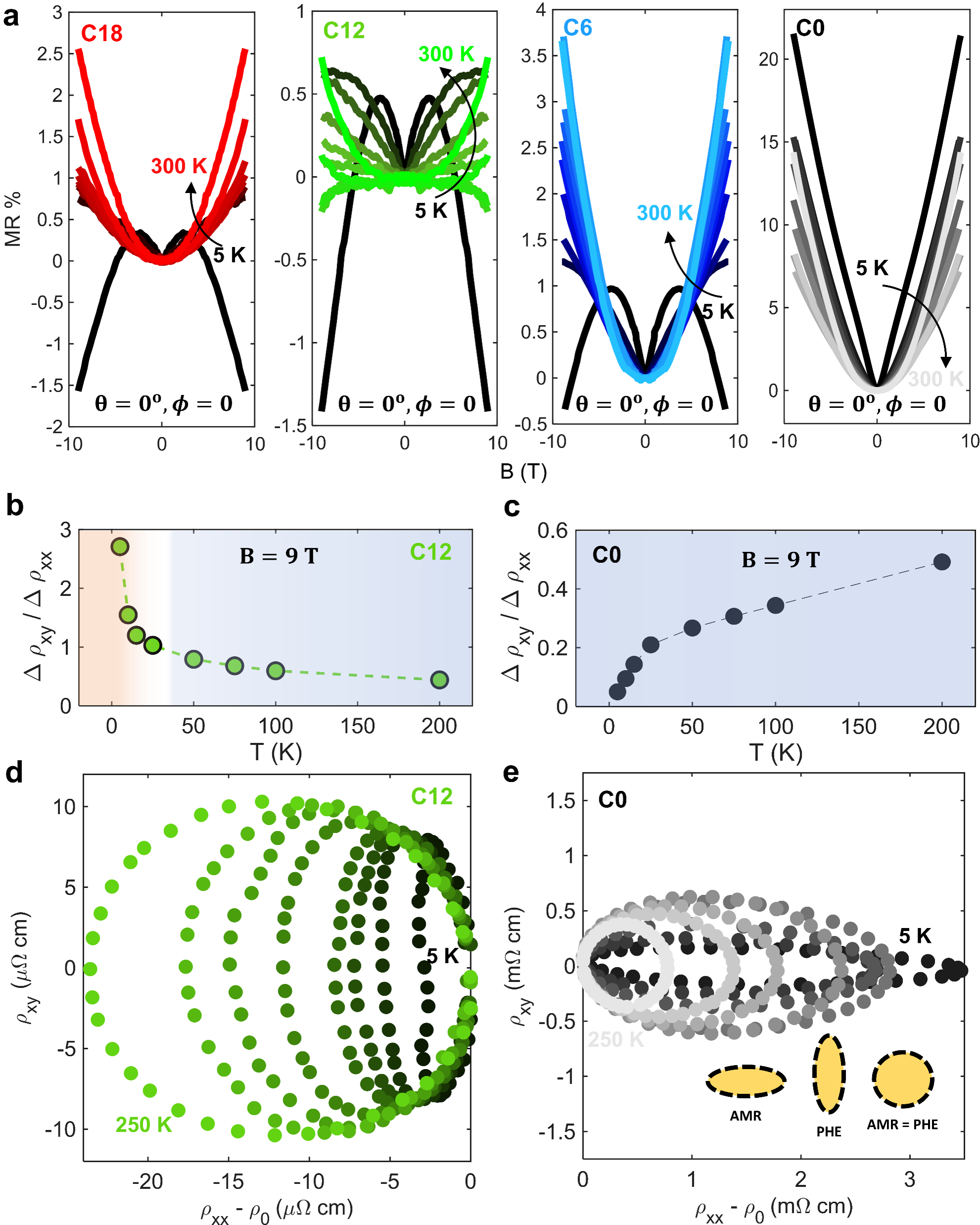}
    	\caption{\textbf{Temperature evolution of the magnetotransport in CGeSn:} (a) Normalized magnetoresistance as a function of magnetic field measured between 5 and 300 K for the reference GeSn alloy (C0) and the carbon-alloyed samples. (b,c) Temperature dependence of the PHE-to-AMR amplitude ratio, $\Delta\rho_{xy}/\Delta\rho_{xx}$, for C12 and C0. (d,e) Parametric representation of the AMR and PHE amplitudes for C12 and C0 after subtraction of the temperature dependent zero-field resistivity, $\rho_0(T)$. The inset in (e) illustrates the characteristic trajectories corresponding to PHE-dominated, AMR-dominated, and comparable AMR/PHE responses. The blue/orange gradient in panels (b,c) corresponds to regions consistent with orbital and chiral-anomaly transport, respectively.}
    	\label{fig:Fig4}
    \end{figure}

\subsection{Temperature Evolution of the Magnetotransport}\label{TDep}

    Lastly, probing the temperature dependence of the studied observables (NLMR, PHE, and AMR) provides additional information about the conductivity enhanced transport identified above. In all CGeSn alloys, the NLMR weakens systematically with increasing temperature and disappears between 25 and 40 K (\textcolor{blue}{Fig.~\ref{fig:Fig4}(a)}), whereas the reference GeSn alloy (C0) exhibits positive magnetoresistance over the entire temperature range investigated.

    \vspace{1em}

    Direct comparison of the PHE and AMR amplitudes is often challenging because their absolute magnitudes can vary strongly relative to material specific scattering mechanisms and device geometry \cite{Li2019,Li2018,Pavlosiuk2019,Kumar2018,Zhang2019,Wu2018}. A more robust measure is therefore provided by the ratio $\Delta\rho_{xy}/\Delta\rho_{xx}$, which tracks the relative importance of the PHE and AMR while minimizing material dependent and sample specific scaling effects. As established in \textcolor{blue}{Fig.~\ref{fig:Fig3}}, the PHE is dominant in CGeSn. Remarkably, for all carbon-alloyed samples (C12 shown in \textcolor{blue}{Fig.~\ref{fig:Fig4}(b)}), $\Delta\rho_{xy}/\Delta\rho_{xx}$ decreases toward unity within the same temperature interval (25-40 K) over which the NLMR is completely suppressed. In contrast, the ratio remains well below unity throughout the measured temperature range in the reference alloy (\textcolor{blue}{Fig.~\ref{fig:Fig4}(c)}). The coincident suppression of these independent transport signatures strongly indicates that they originate from the same underlying transport mechanism.

    \vspace{1em}

    Additional insight is obtained by examining the AMR and PHE amplitudes individually. Adapting the procedure of Ref.~\cite{Liang2018}, the angular transport data of \textcolor{blue}{Fig.~\ref{fig:Fig3}(a,b)}, acquired at different temperatures, are recast as parametric plots after subtraction of the temperature dependent zero field resistivity, $\rho_0(T)$, allowing all trajectories to share a common origin (\textcolor{blue}{Fig.~\ref{fig:Fig4}(d,e)}). As illustrated in the inset of \textcolor{blue}{Fig.~\ref{fig:Fig4}(e)}, horizontal ellipses correspond to AMR-dominated transport, vertical ellipses to PHE-dominated transport, and circles to comparable AMR and PHE contributions. This representation immediately highlights the distinct transport evolution of CGeSn and the parent compound GeSn. At 5 K, C12 exhibits pronounced vertical ellipses, reflecting the dominance of the PHE expected from chiral-anomaly-driven transport, whereas C0 exhibits horizontal ellipses characteristic of conventional AMR-dominated transport. With increasing temperature, both systems evolve continuously toward nearly circular trajectories as the transport anisotropy is progressively suppressed. The convergence toward a common, nearly isotropic response is consistent with the disappearance of the conductivity enhanced transport channel identified throughout the preceding measurements in CGeSn and the softening of orbital AMR in the GeSn. The operative high-temperature scattering mechanism common to both the CGeSn and GeSn samples is likely alloy disorder, which structural analysis suggests should be predominantly isotropic in the as-grown material.

    \vspace{1em}
    
    The convergence of these independent transport signatures toward a common crossover temperature demonstrates that the NLMR and PHE originate from the same conductivity enhanced transport channel in CGeSn. This remarkable internal consistency provides a stringent validation of the transport interpretation and shows that independent magnetotransport observables simultaneously identify a common underlying mechanism which is consistent with the chiral-anomaly and a direct result of alloy engineering.

\vspace{1em}
\section{Conclusion}\label{Conclusion}

    A strategy of alloy engineering via dilute carbon incorporation into the group-IV semiconductor GeSn drives the emergence of a distinct magnetotransport regime characterized by negative longitudinal magnetoresistance and a robust planar Hall effect. The systematic magnetic field, angular, temperature, and composition evolution of these independent transport signatures follows the established phenomenology of chiral-anomaly transport in topological materials. Enabled by the exceptionally weak orbital magnetoresistance of CGeSn, decomposition of the planar transport further reveals prominent conductivity enhancement in the parallel transport channel, further strengthening this interpretation. The various predictions of topological phases in GeSn in conjunction with the transport phenomenology observed in this work set clear benchmarks for future theoretical band structure calculations and spectroscopic measurements to confirm the existence, nature, and microscopic origin of a prospective phase in CGeSn, where short-range ordering plays a key role in material properties. Accurate band structure calculations of dilute semiconductor alloys are computationally challenging for traditional DFT methods, a point emphasized when SRO effects are included and explicit local atomic ordering and strain configurations become critical. Dilute semiconductor alloys are promising for a variety of applications in optoelectronics and quantum transport, motivating further improvement in the numerical methods used to simulate condensed matter systems.

    \vspace{1em}
        
    These results more generally suggest that similar material design approaches focusing on alloys that promote local atomic ordering can systematically drive emergent phenomena such as the chiral-anomaly transport signatures identified in this work. By extending the chiral-anomaly transport phenomenology into a CMOS compatible materials platform, this work establishes dilute alloy engineering as a powerful material design strategy for integrating novel transport phenomena into mainstream semiconductor technology.

\vspace{1em}
\section*{Methods}

\subsection*{Material Growth}

    The approximately 300 nm thick CGeSn layers were grown in an industry compatible AIXTRON TRICENT reduced pressure chemical vapor deposition (RPCVD) reactor on 200 mm Ge-buffered Si wafers. The hydride Ge\textsubscript{2}H\textsubscript{6} and the halides CBr\textsubscript{4} and SnCl\textsubscript{4} were used as precursors for Ge, C, and Sn, respectively. During the epitaxial growth of the GeSn alloy, the partial pressures of Ge\textsubscript{2}H\textsubscript{6} and SnCl\textsubscript{4} were kept constant, while only the CBr\textsubscript{4} flow was varied. To maintain a constant total gas flow in the reactor, the N\textsubscript{2} flow was adjusted accordingly. The layers presented here were grown at a temperature of 340~$^\circ$C. Further details on the growth conditions can be found elsewhere \cite{Concepcion2025}.

\subsection*{Structural and Compositional Characterization}

    The Sn concentration in each sample was determined using two independent techniques, Rutherford backscattering spectrometry (RBS) and X-ray diffraction (XRD). The C concentration was determined directly by calibrated secondary ion mass spectrometry (SIMS). All values obtained from these measurements are summarized in \textcolor{blue}{Table~\ref{tab:S1}}. Based on the measured carbon concentrations, the samples are labeled as C0, C6, C12, and C18. Here, C0 corresponds to the reference GeSn layer, while C6, C12, and C18 correspond to CGeSn alloys with carbon concentrations of 0.06, 0.12, and 0.18 at.\%, respectively, as discussed in the main text.

    \begin{table}[h]
        \fontsize{7pt}{7pt}\selectfont
        \centering
        \caption{\textbf{Structural and compositional parameters of the GeSn:C samples:} GeSn layer thickness and Sn and C concentrations determined by RBS, XRD, and SIMS, respectively.}
        \label{tab:1}
        \begin{tabular*}{\textwidth}{@{\extracolsep\fill}lcccc@{\extracolsep\fill}}
            \\
            \hline
            Sample & GeSn thick. (nm) & Sn (RBS, \%) & Sn (XRD, \%) & C (SIMS, \%) \\
            \hline
            C0  & 310 & 13.5 & 14.4 & 0.00 \\
            C6  & 297 & 15.5 & 15.2 & 0.06 \\
            C12 & 300 & 15.3 & 14.6 & 0.12 \\
            C18 & 275 & 18.0 & 16.1 & 0.18 \\
            \hline
        \end{tabular*}
    \end{table}

\subsection*{Device fabrication}

    Devices were fabricated using standard cleanroom microfabrication techniques. Hall bar mesa structures were defined on CGeSn samples by optical lithography and dry etching in a Cl\textsubscript{2}/Ar plasma. Ti/Al contacts (20/200 nm) were deposited by electron beam evaporation and patterned by liftoff. The Hall bar width was 140 $\mu$m, and the distance between voltage contacts was 250 $\mu$m.

\subsection*{Hall Effect Modeling and Data Processing}

    All magnetotransport measurements were performed on Hall bars and thus $R_{xx}$ and $R_{xy}$ can be determined simultaneously. Prior to analysis, all $R_{xx}$ and $R_{xy}$ data were symmetrized and antisymmetrized, respectively:

    \vspace{1em}

    \begin{equation}
        \begin{aligned}
            R_{xx}(B) = \frac{R_{xx}(B)+R_{xx}(-B)}{2} & \quad ; \quad R_{xy}(B) = \frac{R_{xy}(B)-R_{xy}(-B)}{2}
        \end{aligned}
    \end{equation}

    \vspace{1em}
    
    Linear fits to $R_{xy}$ (\textcolor{blue}{Fig.~S1(a,b)}) were used to determine the Hall coefficient ($R_H$). Standard equations were then used to estimate carrier concentration ($n_{3D}$) and mobility ($\mu_H$), where $t$ is the device thickness, $e$ is the electron charge, and $\rho_0$ is the zero field resistivity:

    \vspace{1em}

    \begin{equation}
        \begin{aligned}
            R_H = \left(\frac{dR_{xy}}{dB}\right)t & \quad ; \quad n_{3D} = \frac{1}{eR_H} & \quad ; \quad \mu_H = \frac{R_H}{\rho_0} 
            \label{eq:S1}
        \end{aligned}
    \end{equation}

    \vspace{1em}

    Raw data and the extracted values of $n_{3D}$ and $\mu_H$ for all carbon-doped devices (\textcolor{blue}{Table S1}) are summarized in \textcolor{blue}{Supplementary Materials SI-1}.

    \vspace{1em}

    The data were additionally analyzed using a more general $j$-channel fitting to the full field range (\textcolor{blue}{Fig.~S2}). For a conductor with $j$ parallel conducting channels under the influence of a perpendicular magnetic field, the Hall conductivity ($\sigma_{xy}$) can be expressed as:
    
    \vspace{1em}

    \begin{equation}
        \sigma_{xy}(B) = \sum_{i=1}^j \frac{q_in_i\mu_i^2B}{1+(\mu_iB)^2}
    \end{equation}

    \vspace{1em}
    
    where $q_i$, $n_i$, and $\mu_i$ are the charge, carrier concentration, and mobility of the $i$-th channel, respectively. Here, the conductivity is analyzed in the usual way following its matrix definition, where consideration is given for both $\rho_{xx}$ and $\rho_{xy}$ instead of fitting the resistivity directly:

    \vspace{1em}

    \begin{equation}
        \begin{aligned}
            \sigma_{xx}(B) = \frac{\rho_{xx}}{\rho_{xx}^2+\rho_{xy}^2} & \quad ; \quad \sigma_{xy} (B) = \frac{-\rho_{xy}}{\rho_{xx}^2+\rho_{xy}^2}
        \end{aligned}
    \end{equation}

    \vspace{1em}
    
    This analysis shows that there is no improvement to the fitting upon considering more channels and that the uncertainties become unreasonably large (\textcolor{blue}{Table S2}). We therefore consider a single-channel model appropriate for our CGeSn devices. Further discussion and comparison of these modeling methods can be found in \textcolor{blue}{Supplementary Materials SI-1}.

\subsection*{Field dependent Magnetoresistance Modeling}

    The magnetoresistance data presented in the main text were analyzed using quantum interference models appropriate for topological semimetals. The weak antilocalization (WAL) contribution was first modeled using the Lu–Shen formalism \cite{Lu2015,Zhang2015,Lu2016}, which was developed specifically for topological semimetals. Here, the symplectic symmetry required for WAL is given by pseudospin properties of a valley of Weyl or Dirac cones. In addition to the WAL contribution, the fitting expression (\textcolor{blue}{Eq.~(\ref{eq:1}}) included a zero field conductivity offset ($\sigma_0$) and a quadratic magnetic field term accounting phenomenologically for either chiral-anomaly-induced conductivity or orbital magnetoresistance contributions as discussed in the main text. To first order, both effects scale as $B^2$, differing only by sign.

    \vspace{1em}
    
    To further validate the analysis, the data were additionally fitted using a full three dimensional extension of the Hikami–Larkin–Nagaoka (HLN) model \cite{Nakmura2020}. Unlike the Lu–Shen formalism, this approach does not assume vanishing spin–orbit scattering length in order to enforce symplectic symmetry. The corresponding expression is:

    \vspace{1em}

    \begin{equation}
        \Delta\sigma(B)=\frac{Ne^2}{4\pi hl_B}\left[2\zeta\left(\frac{1}{2},\frac{1}{2}+\frac{l_B^2}{l^2}\right)+\zeta\left(\frac{1}{2},\frac{1}{2}+\frac{l_B^2}{l_{\phi}^2}\right)-3\zeta\left(\frac{1}{2},\frac{1}{2}+\frac{4l_B^2}{l_{SO}^2}+\frac{l_B^2}{l_\phi^2}\right)\right]
        \label{eq:S2}
    \end{equation}

    \vspace{1em}

    where $N$ denotes the number of independent interference channels contributing to localization, while $l_B$, $l_\phi$, and $l_{SO}$ correspond to the magnetic length, phase coherence length, and spin–orbit scattering length, respectively. $\zeta$ denotes the Hurwitz zeta function.

    \vspace{1em}
    
    Owing to the relatively large number of free parameters in \textcolor{blue}{Eq.~\ref{eq:S2}}, additional fitting constraints (such as fixing $N$ to an integer ($N=1,2$)) were required to obtain reasonable solutions. In principle, initial guesses and verification of these parameters requires a full study and additional band structure considerations, as was carried out by Ref. \cite{Nakmura2020}. In this work, the three dimensional HLN analysis was employed to verify the robustness of the Lu–Shen fitting and to confirm the three dimensional nature of the observed WAL response. Including the same quadratic $B^2$ contribution used in the Lu–Shen analysis yielded nearly identical estimates of $C_W$, as discussed in the main text. The close agreement between both approaches (\textcolor{blue}{Fig.~S3}) supports the validity of the extracted transport parameters. A direct comparison between the fitting routines is provided in \textcolor{blue}{Supplementary Materials SI-2}, where the extracted values of $C_W$ and $l_\phi$ for each model are compared.

\subsection*{Angular Planar Hall and Anisotropic Magnetoresistance Modeling}

    In the Hall bar geometry employed here (\textcolor{blue}{Fig.~S4}), the current density is applied entirely along the $x$ direction. Under this condition:

    \vspace{1em}
    
    \begin{equation}
        \rho_{xx}(\phi)=\rho_{\phi=90}-(\rho_{\phi=90}-\rho_{\phi=0})\cos^2\phi
    \end{equation}
    
    \begin{equation}
        \rho_{xy}(\phi)=-(\rho_{\phi=90}-\rho_{\phi=0})\sin{\phi}\cos{\phi}
    \end{equation}

    \vspace{1em}

    which correspond to \textcolor{blue}{Eq.~(2)} in the main text when the amplitudes $\Delta\rho_{xx}$ and $\Delta\rho_{xy}$ are explicitly written out. A simple derivation of these functional forms is provided in \textcolor{blue}{Supplementary Materials SI-3}.

    \vspace{1em}

    In practice, several experimental nonidealities must be considered when analyzing the angular transport response. The dominant contribution originates from the conventional Hall effect caused by a small misalignment between the magnetic field and the sample plane. This parasitic component contributes to both $\rho_{xx}$ and $\rho_{xy}$.

    \vspace{1em}

    Conventionally, these effects are removed through symmetrization or antisymmetrization of measurements obtained at opposite magnetic fields. Similarly, we can directly incorporate these contributions into the fitting procedure by introducing odd-in-field sinusoidal terms. At fixed magnetic field, the angular dependence was fitted using:

    \vspace{1em}

    \begin{equation}
        \rho_{xx}(\phi)=A_1\sin(\phi+\phi_1)+A_2\cos^2(\phi+\phi_2)+A_3
    \end{equation}
    
    \begin{equation}
        \rho_{xy}(\phi)=B_1\sin(\phi+\phi_1)+B_2\sin(\phi+\phi_2)\cos{(\phi+\phi_2)}+B_3
    \end{equation}

    \vspace{1em}

    By comparison with \textcolor{blue}{Eq.~(2)} in the main text, the coefficients $(A_2,B_2)$ correspond to the amplitudes of $\Delta\rho_{xx}$ and $\Delta\rho_{xy}$, while $A_3$ corresponds to $\rho_{\phi=90}$, the orthagonal transport channel. The terms $(A_1,B_1)$ account for residual conventional Hall contributions arising from field misalignment, whereas $B_3$ accounts for a small offset associated with Hall bar geometrical asymmetry. In short, small ordinary Hall contributions arising from residual out-of-plane field misalignment were separated from the magnetotransport through their distinct angular periodicity \cite{Liang2018}.

    \vspace{1em}
    
    For an isotropic system in the semiclassical limit, the AMR and PHE amplitudes are equivalent and related through the resistivity anisotropy \cite{Burkov2017}:

    \vspace{1em}
    
    \begin{equation}
        \Delta\rho_{xx}=\Delta\rho_{xy} =\rho_{\phi=90^\circ}-\rho_{\phi=0^\circ}
    \end{equation}

    \vspace{1em}
    
    where $\rho_{\phi=90^\circ}$ and $\rho_{\phi=0^\circ}$ denote the resistivities measured for an in-plane magnetic field applied orthogonal and parallel to the current direction, respectively. However, as discussed in the main text, this is not typically the case, so careful fitting needs to be performed on both signals. The amplitudes $\Delta\rho_{xx}$ and $\Delta\rho_{xy}$ were obtained from simultaneous fits to the angular dependence of $\rho_{xx}$ and $\rho_{xy}$ and the parallel and orthogonal transport channels were subsequently reconstructed from the fitted values.

\subsection*{Author Contributions}

    O.C. and A.J.D. performed the material growth. O.C., P.K. and A.J.D. fabricated the devices. O.C., P.K., M.D.R., and P.Z. performed the low-temperature transport measurements. M.D.R., M.C.C., P.Z., and J.B. performed the data analysis, modeling, and fitting. N.K and D.B. planned and coordinated the work. M.D.R., N.K., and D.B. wrote and edited the manuscript. K.I., D.G., and T.S. provided insight, helpful discussion and interpretation regarding the data and analysis. All authors further contributed to discussion and interpretation of the data.

\subsection*{Conflicts of Interest}

    The authors declare no conflicts of interest.

\subsection*{Data Availability Statement}

    The data supporting the findings of this study are available from the corresponding authors upon reasonable request. In addition, data is archived and maintained in the JuelichDATA repository.

\clearpage
\beginsupplement

\section*{SI-1: Hall effect, ECV, and Resistance Measurements}

    Hall-effect parameters reported in the main text are derived from a low-field, single-carrier fitting to the Hall resistance ($R_{xy}$). Here, we show the detailed results for that fitting as well as a comparison with a more comprehensive single- and double-channel fitting after conversion to conductivity (\textcolor{blue}{Methods}), concluding that there is no improvement and significant error is introduced when considering a second channel.

\subsection*{SI-1.1: Single-channel Hall fitting at low-fields}

\begin{figure}[htbp]
    	\centering
    	\includegraphics[width=1\textwidth]{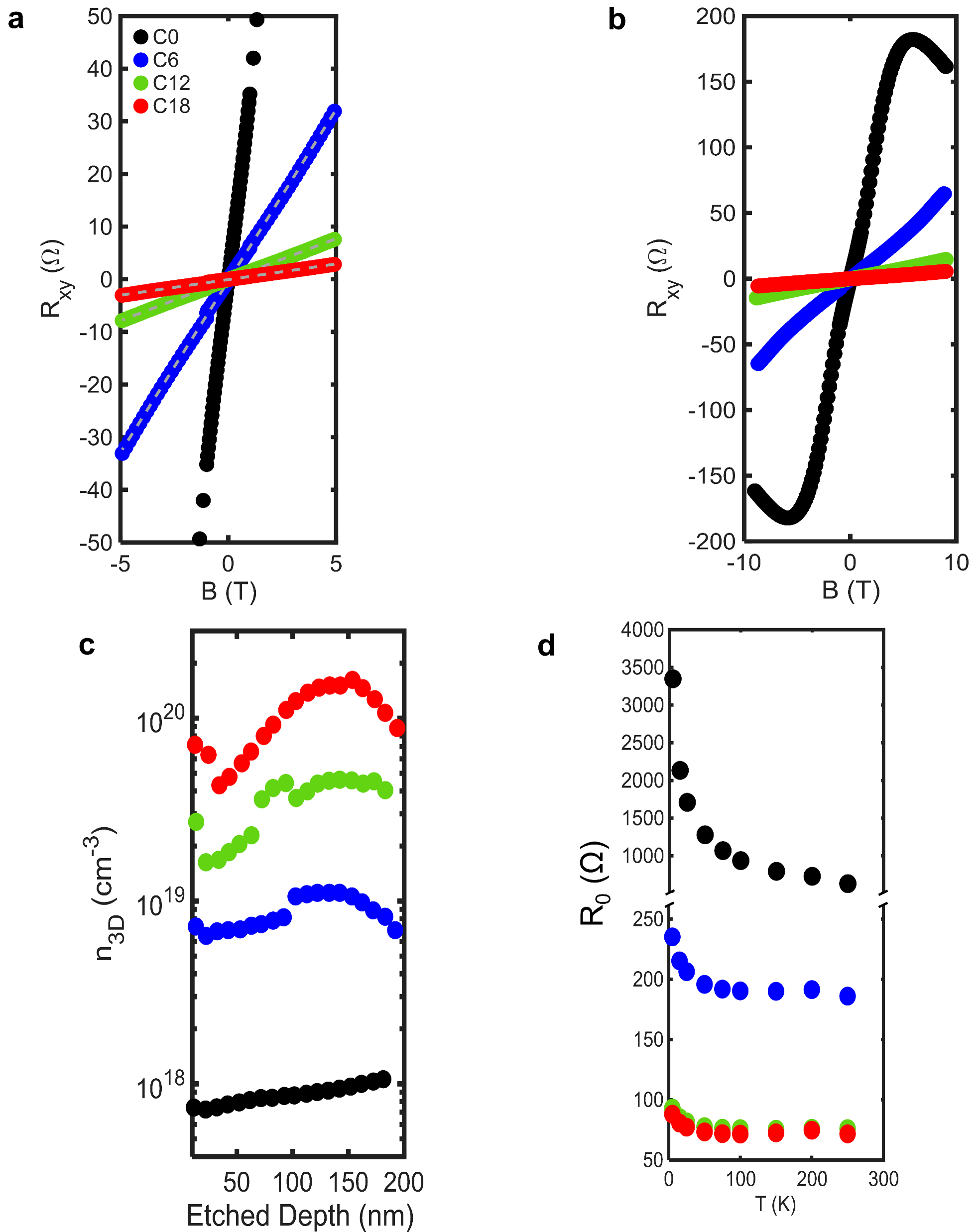}
    	\caption{\textbf{Low-field Characterization:} (a) Low-field fits to the Hall effect for C6, C12, and C18. Grey dashed lines indicate the linear fit. (b) Full-field data (c) layer-resolved ECV measurements (d) Temperature dependence of the resistance at zero-field}
    	\label{fig:Sup_S1}
    \end{figure}

    The CGeSn samples show a predominantly linear Hall response with a positive slope, indicative of hole transport (\textcolor{blue}{Fig.~\ref{fig:Sup_S1}(a,b)}). The decreasing Hall slope with increasing carbon doping reflects an increase in carrier concentration, which is also confirmed by the layer-resolved ECV measurements (\textcolor{blue}{Fig.~\ref{fig:Sup_S1}(c)}) and consistent with the temperature-dependent resistance (\textcolor{blue}{Fig.~\ref{fig:Sup_S1}(d)}). The extracted values of $n_{3D}$ and $\mu_H$ for all carbon-doped devices are summarized in \textcolor{blue}{Table~\ref{tab:S1}} using a simple linear fit to the Hall resistance (\textcolor{blue}{Methods}).

    \begin{table}[htbp]
        \fontsize{7pt}{7pt}\selectfont
    	\centering
    	\caption{\textbf{Low-field, single-channel Hall Analysis Parameters}}
    	\label{tab:S1}
    	\begin{tabular*}{\textwidth}{@{\extracolsep\fill}lccr@{\extracolsep\fill}}
    		\\
    		\hline
    		Sample & $n_{3D}$ ($10^{19}cm^{-3}$) & $\mu_H$ ($cm^2/Vs$) \\
    		\hline
    		C6 & $0.3226$ & 494.6 \\
    		C12 & $1.335$ & 298.8 \\
            C18 & $3.826$ & 120.2 \\
    		\hline
    	\end{tabular*}
    \end{table}

    \clearpage

\clearpage

\subsection*{SI-1.2: Comparison of single- and -double-channel Hall fitting for the Extended Field Range}

\begin{figure}[htbp]
    	\centering
    	\includegraphics[width=1\textwidth]{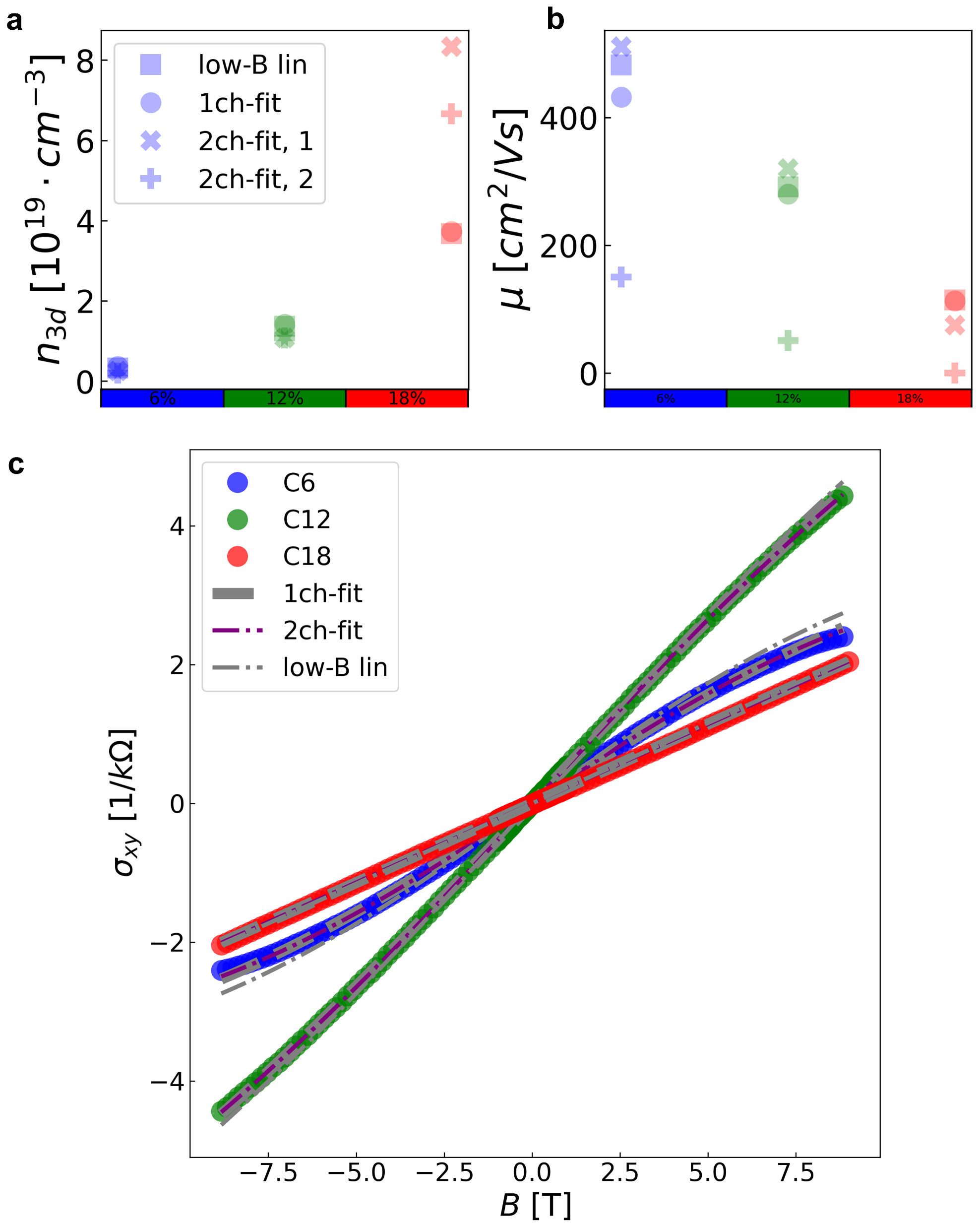}
    	\caption{\textbf{Full-field Hall effect Characterization:} Comparison of (a) $n_{3D}$ and (b) $\mu$ calculated by a simple low-B fitting (as in Fig.~\ref{fig:Sup_S1}), and full field range single- and double-channel fittings. (c) All fitting curves superimposed upon the experimental Hall conductivity. The large spread and error in the double-channel parameters indicates that the single-channel model most accurately represents the data.}
    	\label{fig:Sup_S2}
    \end{figure}

    The nonlinearity at high-field in the Hall effect suggests that a double-channel fit may be more suitable to the data presented in the main text. This was tested by performing a more complete Hall effect analysis which models the data over the full field range. A comparison of the low-B linear and full-field single-/double-channel fittings are given for C6, C12, and C18 in \textcolor{blue}{Fig.~\ref{fig:Sup_S2}} and \textcolor{blue}{Table~\ref{tab:S2}}.

    \vspace{1em}

    Looking at \textcolor{blue}{Table~\ref{tab:S2}}, the low-B linear and single-channel fittings are in close agreement and the relative error in single-channel fitting parameters is low, being generally outside of the significant digit range. Nonetheless, the full single-channel fitting provides a better estimate of both $n_{3D}$ and $\mu$ because it considers the entire field range as well as the mixing of $\rho_{xx}$ and $\rho_{xy}$ in the conductivity matrix whereas the low-B linear fit implicitly assumes that $\rho_{xx}>>\rho_{xy}$ (\textcolor{blue}{Methods}).

    \vspace{1em}
    
    In contrast, the double-channel analysis produces large errors in all fitting parameters (\textcolor{blue}{Table~\ref{tab:S2}}) for the considered samples, indicating that a double-channel fitting is not reasonable for these devices. While the double-channel fitting at least converges for C6 and C12, it does not converge within constraints for C18 as seen in the table. While \textcolor{blue}{Fig.~\ref{fig:Sup_S2}(c)} demonstrates that the single- and double-channel methods give almost indistinguishable fittings to the data, the unreasonable error in fitting coefficients for the double-channel methods precludes its consideration (\textcolor{blue}{Fig.~\ref{fig:Sup_S2}(c))}.

    \begin{table}[htbp]
        \fontsize{7pt}{7pt}\selectfont
    	\centering
    	\caption{\textbf{Comparison of Hall Analysis Parameters}}
    	\label{tab:S2}
    	\begin{tabular*}{\textwidth}{@{\extracolsep\fill}lccccr@{\extracolsep\fill}}
    		\\
    		\hline
    		Sample & Fitting Method & Channel 1 [$n_{3D}$ ($10^{19}cm^{-3}$)] & Channel 1 [$\mu_H$ ($cm^2/Vs$)] & Channel 2 [$n_{3D}$ ($10^{19}cm^{-3}$)] & Channel 2 [$\mu_H$ ($cm^2/Vs$)] \\
    		\hline
    		C6 & low-B Linear & $0.33$ & $482.7$ & - & - \\
            - & 1-channel & $0.37\pm0.00$ & $432.1\pm1.2$ & - & - \\
            - & 2-channel & $0.25\pm0.51$ & $511.0\pm255.0$ & $0.20\pm0.43$ & $150.2\pm1298$ \\
            C12 & low-B Linear & $1.37$ & $291.7$ & - & - \\
            - & 1-channel & $1.42\pm0.00$ & $280.5\pm0.1$ & - & - \\
            - & 2-channel & $1.07\pm1.07$ & $320.3\pm80.4$ & $1.07\pm0.44$ & $51.5\pm217.8$ \\
            C18 & low-B Linear & $3.68$ & $114.6$ & - & - \\
            - & 1-channel & $3.73\pm0.01$ & $113.1\pm0.2$ & - & - \\
            - & 2-channel & $8.33$ & $75.5$ & $6.67$ & $0.0$ \\
    		\hline
    	\end{tabular*}
    \end{table}

\section*{SI-2: Comparison of Magnetotransport Models}

\begin{figure}[htbp]
    	\centering
    	\includegraphics[width=1\textwidth]{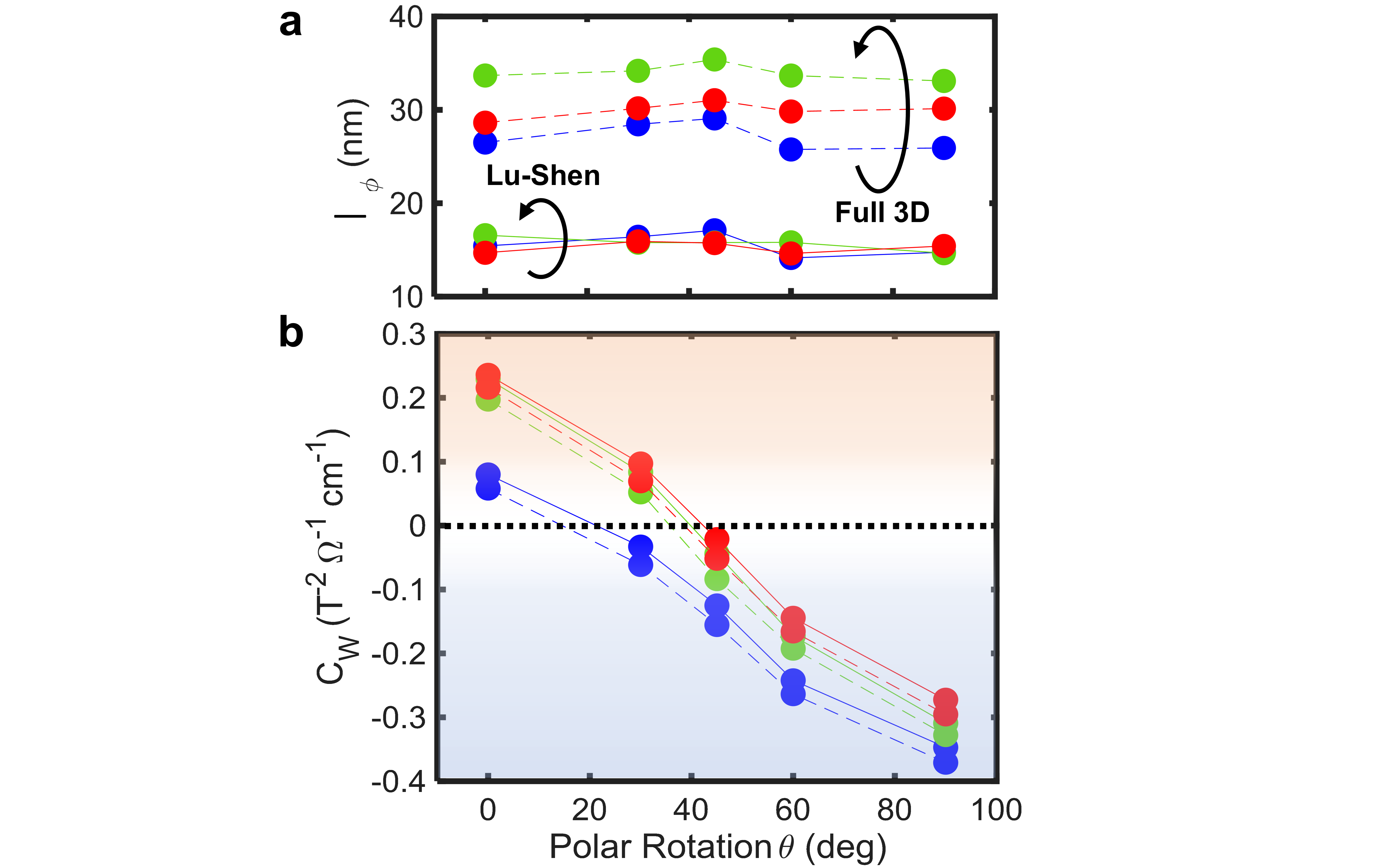}
    	\caption{\textbf{Magnetotransport Model Parameters:} Comparison of (a) $l_\phi$ and (b) $C_W$ derived from WAL fittings using the Lu-Shen (full lines) and full 3D models (dashed lines) where blue, green, and red correspond to C6, C12, and C18, respectively. The blue/orange gradient in the bottom panel corresponds to regions consistent with orbital and chiral-anomaly transport, respectively.}
    	\label{fig:Sup_S3}
    \end{figure}

    Magnetoconductivity was analyzed using the Lu-Shen model for chiral carriers in the strong spin-orbit coupling limit \cite{Lu2015,Lu2016}. To verify the robustness of the extracted transport parameters, all datasets were additionally analyzed using the full three-dimensional localization framework developed by Nakamura \textit{et al.} \cite{Nakmura2020} (\textcolor{blue}{Methods}). Both approaches yielded consistent values for the extracted transport parameters used throughout the manuscript (\textcolor{blue}{Fig.~\ref{fig:Sup_S3}(a,b))}.

    \vspace{1em}
    
    In general, restricting the range of fitting for either the 3D or Lu-Shen models has the effect of slightly enhancing the extracted $l_\phi$ values because the fitting constraints on the WAL are strictly adhered to. The tradeoff is then that $C_W$ will be underestimated as the upturn in conductivity occurs at moderate fields. For all fittings, we chose a field range such that $C_W$ could be properly estimated while estimates of $l_\phi$ are not strongly underrepresented. This choice of fitting range in order to capture the global behavior is likely the reason for the difference in $l_\phi$ determined from both methods in \textcolor{blue}{Fig.~\ref{fig:Sup_S3}(a)}.
    
\section*{SI-3: Derivation of PHE and AMR Formulae and Limitations}

\begin{figure}[htbp]
    	\centering
    	\includegraphics[width=1\textwidth]{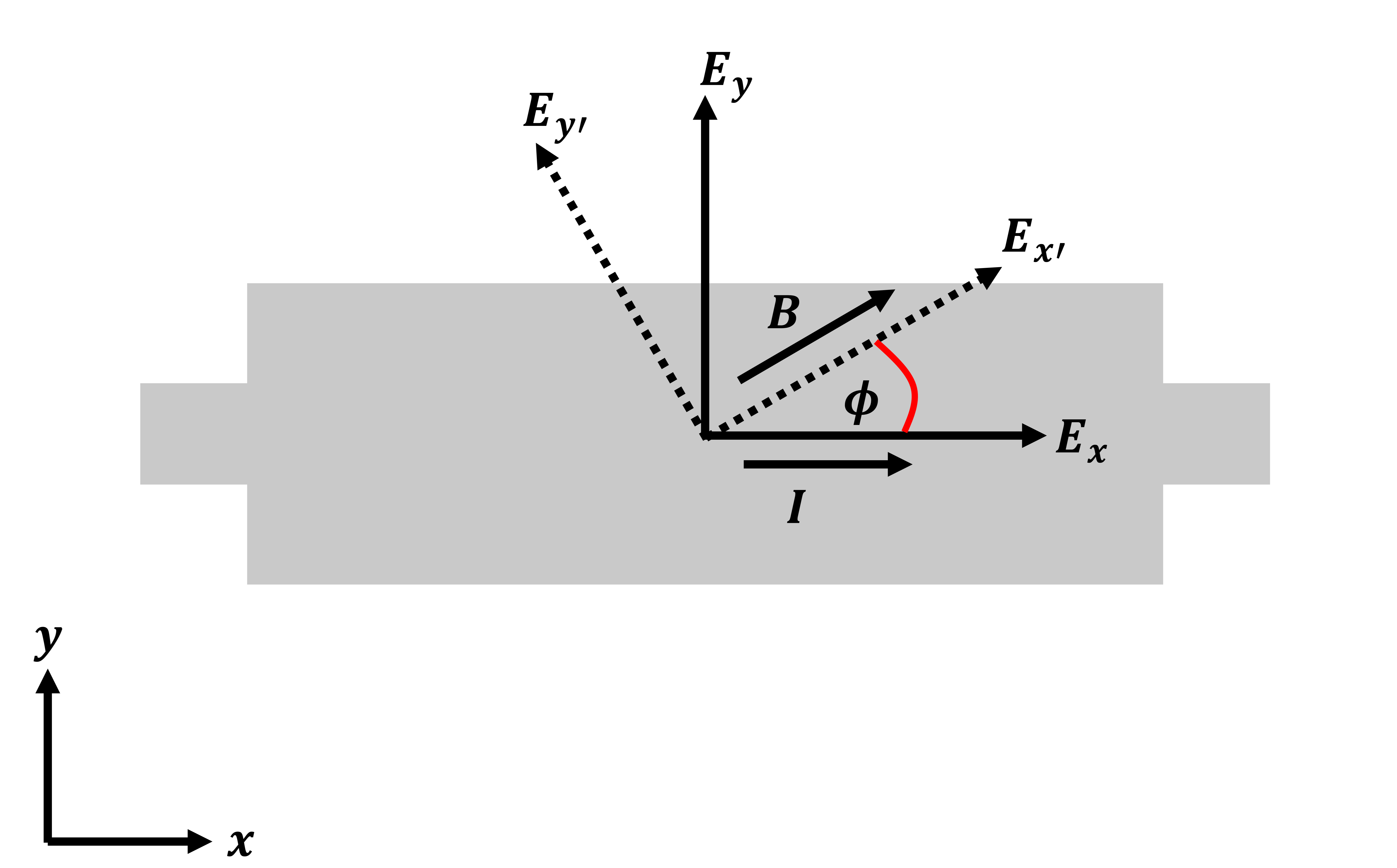}
    	\caption{\textbf{Rotation Convention:} Schematic of the rotation between $B$ and $E$ describing the angular variation of the resistance}
    	\label{fig:Sup_S4}
    \end{figure}

    For a general conductor in which an in-plane magnetic field modifies the resistivity tensor, anisotropic magnetoresistance (AMR) and the planar Hall effect (PHE) can arise naturally \cite{Liang2018,Liu2019}. Such behavior may originate from anisotropic Fermi surfaces, magnetic interactions, or topological transport effects. The resistivity tensor is first expressed in the coordinate frame (\textcolor{blue}{Fig.~\ref{fig:Sup_S4}}) defined by the magnetic field $B$, where the $x'$ and $y'$ axes are oriented parallel and perpendicular to $B$, respectively:

    \vspace{1em}

    \begin{equation}
        \begin{aligned}
            \begin{pmatrix}
                E_{x'} \\
                E_{y'}
                \end{pmatrix}
                \begin{pmatrix}
                \rho_{\phi=0} & 0 \\
                0 & \rho_{\phi=90}
                \end{pmatrix}
                \begin{pmatrix}
                j_{x'} \\
                j_{y'}
            \end{pmatrix}
        \end{aligned}
        \label{eq:S1}
    \end{equation}

    \vspace{1em}

    Here, $E$ and $j$ denote the electric field and current density, respectively, while $\rho_{\phi=0}$ and $\rho_{\phi=90}$ correspond to the resistivities measured for magnetic field orientations parallel and perpendicular to the applied current.

    \vspace{1em}
    
    The angular dependence of the resistivity is obtained through a coordinate transformation between the $(x',y')$ frame defined by $B$ and the laboratory frame $(x,y)$:

    \vspace{1em}

    \begin{equation}
        \begin{aligned}
            \begin{pmatrix}
                E_{x} \\
                E_{y}
                \end{pmatrix}
                \begin{pmatrix}
                \cos\phi & -\sin\phi \\
                \sin\phi & \cos\phi
                \end{pmatrix}
                \begin{pmatrix}
                \rho_{\phi=0} & 0 \\
                0 & \rho_{\phi=90}
                \end{pmatrix}
                \begin{pmatrix}
                \cos\phi & \sin\phi \\
                -\sin\phi & \cos\phi
                \end{pmatrix}
                \begin{pmatrix}
                j_x \\
                j_y
            \end{pmatrix}
        \end{aligned}
    \end{equation}

    \vspace{1em}

    The solutions of this matrix equation correspond to the formulae given as \textcolor{blue}{Eq.~(2)} in the main text and the \textcolor{blue}{Methods}.

    \vspace{1em}

    Both the AMR and PHE are even with respect to magnetic field. Consequently, the fitting approach implemented here effectively separates the even-in-field transport response from odd-in-field Hall contributions. While these odd components may contain information relevant to topological transport phenomena such as the anomalous Hall effect (AHE) or anomalous in-plane Hall effect (AIPHE) \cite{Liang2018_2,Zhang2019,Ge2020}, a detailed investigation of such effects is beyond the scope of the present work.

    \vspace{1em}

    By tracking the magnetic-field and temperature dependence of the even-in-field AMR/PHE response, as well as the extracted components $\rho_{\phi=0}$ and $\rho_{\phi=90}$, behavior consistent with chiral-anomaly-induced transport is observed. Most notably, $\rho_{\phi=0}$ exhibits negative longitudinal magnetoresistance, a characteristic transport signature associated with topological semimetals.

\section*{SI-4: Alternative Origins of Negative Longitudinal Magnetoresistance}

    NLMR alone is insufficient to prove the existence of a topological semimetal state \cite{Andreev2017}. Alternative origins include quantum-limit transport in three-dimensional metals \cite{Goswami2015}, more general Berry-curvature effects \cite{Dai2017,Wiedmann2016}, and percolation or localization effects in disordered conductors \cite{Breunig2017,Xu2019,Hu2007,Bai2019,Baxter1989,Naumann2020,Koike1982,Sivan1988}. Some of these effects are related to current-density inhomogeneity \cite{Yoshida1980}, which may appear unintentionally in experiments and continues to drive discussion regarding the interpretation of magnetotransport measurements in topological materials \cite{Liang2018,Naumann2020}. The precise mechanisms and conditions under which NLMR can emerge therefore remain an active topic of investigation, and experimental observations must be analyzed in the context of complementary transport signatures. Accordingly, interpretation of the present results relies not on NLMR alone, but on the combined evolution of longitudinal magnetoresistance, planar Hall effect, anisotropic magnetoresistance, angular dependence, composition dependence, and temperature dependence. Together, these measurements identify a distinct transport regime in CGeSn whose phenomenology closely parallels that reported in established topological semimetal systems.

\subsection*{SI-4.1 Quantum Limit Transport} 

    It has been shown \cite{Goswami2015} that in the quantum limit ($\omega\tau>>1$), a generic 3D metal can demonstrate negative magnetoresistance. This regime is reached after a critical field that can be defined as follows for a 3D electron gas:

    \vspace{1em}

    \begin{equation}
        B_0 = \frac{\hbar}{e}(2\pi^4n_{3D}^2)^{1/3}
        \label{eq:S3}
    \end{equation}

    \vspace{1em}

    This is an explicit function of the carrier concentration ($n_{3D}$) and therefore the quantum limit field can become of order a several tesla for semiconducting materials that have low $n_{3D}\approx10^{17}\mathrm{cm}^{-3}$. 

    \vspace{1em}
    
    We can exclude this mechanism because even for our lightly doped C6 samples, $n>10^{18}\mathrm{cm}^{-3}$ (\textcolor{blue}{Table~\ref{tab:S1}}), setting $B_0$ outside of the possible experimental range of values. The lowest $n_{3D}\approx4*10^{18}\mathrm{cm^2/Vs}$ is found for C6, which corresponds to $B_0\approx96$ T.

\subsection*{SI-4.2 Current Jetting} 

    It has been shown that negative magnetoresistance will occur in a generic conductor in which the current density is strongly inhomogeneous \cite{Yoshida1980}. This can happen purely as a consequence of device geometry. In a planar field configuration (where we expect to see the chiral anomaly induced NLMR), these effects are most pronounced. Current jetting is relevant when carrier mobility ($\mu$) is high and its onset is characterized by a critical field ($B_{cyc}=A/\mu$), where $A$ is a constant between 5 and 10 \cite{Liang2018}. Some topological semimetals have $\mu>10^5\mathrm{cm^2/Vs}$ \cite{Liang2014,Zhang2015} while in others, like our CGeSn, $\mu < 10^3\mathrm{cm^2/Vs}$ \cite{Xiong2015}. In the former, $B_{cyc}$ can be a few tesla and thus within the experimental range.

    \vspace{1em}

    We expect that current jetting is not relevant for our CGeSn samples where $\mu$ is low (thus $B_{cyc}$ is outside the experimental range) and the geometry is well defined. The highest mobility is measured for C6, where $\mu\approx500\mathrm{cm^2/Vs}$. This corresponds to $B_{cyc}\approx101$ T.

\subsection*{SI-4.3 Macroscopic Inhomogeneity and Percolation}

    In inhomogeneous conductors, the spatial distribution of metallic atoms and their tendency to form differently conducting paths in the material can lead to unexpected current distributions. In these systems, the transport can often be modeled as a classical resistor network in which the resistors model the combined effects of, for example, ordered and disordered regions of the sample \cite{Hu2005,Hu2007,Li2025,Breunig2017}. The complicated dynamics often lead to nonmonotonic temperature and angular dependencies of the magnetoresistance \cite{Li2025,Hussey1998,Hu2005,Hu2007}.

    \vspace{1em}

    We can exclude this class of mechanisms because our negative magnetoresistance has a monotonic and well behaved dependence on temperature and polar/planar angle dependencies consistent with the chiral anomaly mechanism. The defect size required for macroscopic changes in the current density is greater than 10 $\mu m$ in experiments on silver chalcogenides \cite{Hu2005,Hu2007}. Our samples contain no such defects and have a highly crystalline structure, as indicated in our TEM measurements in the main text. 

    \vspace{1em}
    
    Smaller yet abundant defects can lead to strong weak localization (WL), as has been demonstrated in TIs \cite{Li2025,Xu2019}. Here, negative magnetoresistance often appears at an intermediate temperature range as WL is suppressed by increasing temperature. This is inconsistent with our experimental observations and the clear presence of WAL in all samples.

    \vspace{1em}

    Finally, in systems with strong charge disorder, the Zeeman effect on percolation currents that strengthens with increasing magnetic field has been shown to cause negative magnetoresistance \cite{Breunig2017}. The behavior is expected not to change significantly with angle, inconsistent with our experiment. Additionally, our Hall effect measurements show no indication of strong charge fluctuations (for example mesoscopic conductance fluctuations) or significant charge disorder/puddling.

\subsection*{SI-4.4 Magnetic Impurities}

    Negative magnetoresistance can be observed in magnetic materials, normal materials doped with magnetic adatoms, or normal materials with strong local moments \cite{Kokado2012}. Additionally, in such systems, the Kondo effect can generate negative magnetoresistance at low temperatures.

    \vspace{1em}
    
    We can exclude these mechanisms because there are no magnetic elements or detectable magnetic impurities introduced in these samples. Further, these effects do not have any sort of strong angular dependence, unlike the chiral anomaly. Also, as discussed in the main text, the strength of such negative magnetoresistance is typically much weaker than that observed in our CGeSn devices.

    \vspace{1em}
    
    In several materials where magnetic dopants have been added (either intentionally or accidentally), the Kondo effect can sometimes be measured at low temperatures \cite{Ghosh2025,Hanaki2001}. We see no evidence of the Kondo effect in these devices. 

\subsection*{SI-4.5 Weak Localization} 

    Localization is a general quantum interference phenomenon in condensed matter systems when the dimensions are such that the system is in the quantum diffusive regime.

    \vspace{1em}

    A sample can be roughly considered 2D when its physical thickness becomes less than the Thouless length ($L_T = \sqrt{2l_{in}l_{el}}$), which is defined in terms of the fundamental inelastic ($l_{in}$) and elastic ($l_{el}$) length scales. Here, it is predicted that a transverse magnetic field will suppress localization (giving a negative magnetoresistance), while a parallel field will have no effect. Due to the finite thickness of any real sample in the 2D limit, however, one can observe destruction of localization, albeit at significantly higher fields and a corresponding negative magnetoresistance that persists to very long field ranges. In disordered 2D systems, this negative magnetoresistance can persist to several tesla, as has been studied in depth in, for example, thin 2D metallic films \cite{Bergmann1984}. One can roughly estimate the anisotropy of planar and transverse conductivities ($\sigma_{||}$ and $\sigma_{\perp}$) and characteristic fields ($B_{C,||}$ and $B_{C,\perp}$) in this framework as \cite{Dai2002}:

    \vspace{1em}

    \begin{equation}
        \begin{aligned}
            \frac{\Delta\sigma_{||}}{\Delta\sigma_{\perp}}\approx \frac{2t^2}{L_T^2} & \quad; & \frac{B_{C,||}}{B_{C,\perp}} \approx \frac{2L_T}{\sqrt{2}t} & \quad; & t\leq L_T
        \end{aligned}
        \label{eq:S4}
    \end{equation}

    \vspace{1em}

    We can exclude this mechanism for several reasons. First, our data is well described by 3D localization models, as expected by our relatively thick material layers ($t\approx300$nm). As shown in both the main text (\textcolor{blue}{Fig.~2}) and \textcolor{blue}{Supplementary Materials SI-2}, the extracted coherence lengths do not have any discernible angular dependence. Second, using upper-bound approximations of the mean free path ($l\approx9$ nm) and phase-coherence length ($l_{\phi}\approx30$ nm) from the full 3D model fitting, we can estimate $L_T\approx16.5$ nm, which is far smaller than the sample thickness. Thus, \textcolor{blue}{Eq.~(\ref{eq:S4})} do not apply. Further, within the constraints of these equations, negative magnetoresistance should be more pronounced when the magnetic field is applied out of the plane of the sample. This is opposite to the expectation of the chiral anomaly and our experimental observations.

\subsection*{SI-4.6 Impurity Conduction in Doped Semiconductors}

    For a strongly doped semiconductor, a Mott insulator-metal transition can occur at a critical carrier concentration ($n_1$) where the nominally localized carriers begin to delocalize as the Fermi level approaches a band edge. Further doping eventually pushes the Fermi level into the bands at ($n_2$), after which the carriers largely take on properties of the conduction (valance) band states. For $n_1<n<n_2$, the transport regime is referred to as "impurity conduction", named after the carriers from defect states that influence conduction. This state has been well studied in elemental Si, Ge, and alloys thereof and may unders some conditions lead to negative magnetoresistance \cite{Alexander1968}.

    \vspace{1em}

    Given that we have studied CGeSn alloys of several doping concentrations, we can compare with expectations from this literature. In both Si and Ge, the magnitude of the negative magnetoresistance does not increase systematically with doping for large $n$. In fact, the overall magnitude is observed to decrease in both n-Si and n-Ge and become nearly independent of temperature \cite{Sernelius1979,Silva2015}. Comparing to the values of $n_1$ and $n_2$ given for various Ge alloys in Ref.~\cite{Alexander1968}, our experiment should be well into the regime where negative magnetoresistance due to this phenomenon should decrease with increasing doping concentration. Furthermore, like many of the other mechanisms in this list, there is a relative insensitivity of the effect to angle, which is inconsistent with our experimental observations and that of the chiral anomaly.

\subsection*{SI-4.7 General Berry Curvature} 

    The anomalous velocity term in the equation of motion that gives rise to the chiral anomaly is ultimately a result of finite Berry curvature. While this applies to Weyl and Dirac cones, which are sources/sinks of Berry curvature, an anomalous velocity can be generated anytime there is nonzero Berry curvature near the Fermi level. Since these equations of motion lead to the conductivity enhancement we measure as NLMR, one cannot use it alone to justify with certainty that something is, for example, a Weyl semimetal. 

    \vspace{1em}
    
    Signatures consistent with chiral-anomaly-driven transport are observed and presented in the main text and the engineering of such effects with dilute alloy composition is the important aspect of this work; however, assignment to a specific topological phase is beyond the scope of the present work. Definitive identification will require the spectroscopic measurements and further theory, as emphasized in the main text.

\section*{SI-5: Negative Longitudinal Magnetoresistance in Other Devices}

\begin{figure}[htbp]
    	\centering
    	\includegraphics[width=1\textwidth]{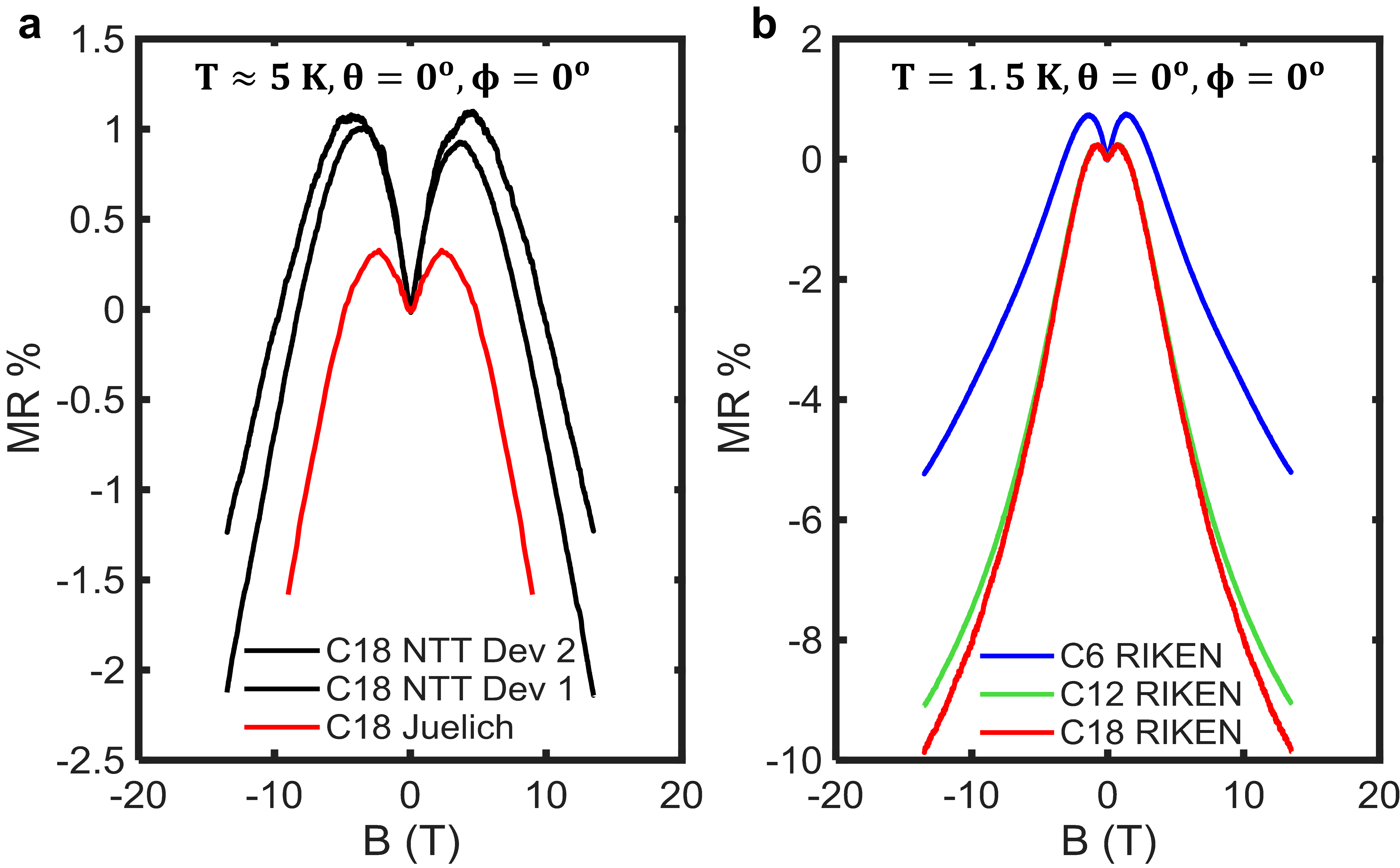}
    	\caption{\textbf{NLMR Data in Other Devices:} NLMR in several other devices fabricated and/or measured at NTT or RIKEN with the same naming convention (C6, C12, C18) as in the main text. (a) NLMR data from the main text (C18 Juelich) is plotted alongside analogous data for two other devices fabricated at NTT. (b) Three devices of various carbon content fabricated at RIKEN.}
    	\label{fig:Sup_S5}
    \end{figure}

    In the main text, we study four large, standard Hall bar devices that were fabricated in the J\"ulich lab. Here, we present magnetoresistance data for five additional Hall bar devices of varying sizes and shapes measured and fabricated at NTT and RIKEN to show reproducibility of the basic effect between devices (\textcolor{blue}{Fig.~\ref{fig:Sup_S5}}). The large planar area devices ($L,w\approx200\mu m$) in the main text show a robust NLMR signature that is of the order a couple of percent at $T=5$ K. The devices are all of identical planar dimensions with small variances in thickness (\textcolor{blue}{Table~1}, main text) The devices in \textcolor{blue}{Fig.~\ref{fig:Sup_S5}} are of smaller planar dimensions (RIKEN: $L,w\approx10\mu m$), (NTT: $L,w\approx20\mu m$) and the base temperature is lower ($T\approx1.5$ K). We see a larger NLMR at lower temperatures, as expected of chiral-anomaly induced transport, and a trend in NLMR amplitude with carbon concentration that is consistent with that presented in the main text (\textcolor{blue}{Fig.~\ref{fig:Sup_S5}(b)}). The most direct comparison is for devices measured at approximately the same temperature (\textcolor{blue}{Fig.~\ref{fig:Sup_S5}(a)}) and it is seen that the NLMR amplitude is similar although there are differences in the detailed variations in magnetoresistance. We cannot comment quantitatively on the influence of sample size and low-temperature variations on the NLMR amplitude and thus we suggest that this comparison is qualitative, but nonetheless demonstrates reproducibilty of the NLMR. Exploring size-effects and the detailed influence of temperature is a subject of future work.

    \clearpage

\end{doublespacing}

\renewcommand\refname{References}
\begin{footnotesize}
\bibliographystyle{unsrt.bst} 
\textnormal{\bibliography{Arxiv_bibliography.bib}}
\end{footnotesize}
\newpage

\end{document}